\documentclass[11pt,a4paper]{article}

\usepackage[T1]{fontenc}
\usepackage{lmodern}
\usepackage[margin=27mm]{geometry}
\usepackage{amsmath,amssymb}
\usepackage{microtype}
\usepackage{array,booktabs,tabularx}
\usepackage{graphicx}
\usepackage{placeins}
\usepackage[backend=biber,style=numeric,sorting=none]{biblatex}
\usepackage[hidelinks]{hyperref}

\numberwithin{equation}{section}
\newcolumntype{Y}{>{\raggedright\arraybackslash}X}

\begin{document}
\begin{center}
{\Large Notes on Elliptic Functions and Classical Mechanics\\[3pt]
from a Common Canonical Hamiltonian}
\par\medskip
Graham Hesketh
\end{center}
\vspace{0.75\baselineskip}

\begin{abstract}
These tutorial notes derive familiar systems of classical mechanics and
elliptic-function theory from a common canonical Hamiltonian hierarchy.
The examples comprise the Euler and Lagrange tops, the conservative
Duffing oscillator, Jacobi and Dixon elliptic functions, and lemniscate
functions and exponentials. Conserved modal powers reduce the dynamics
to a scalar elliptic equation, while logarithmic derivatives reconstruct
the canonical modes in Weierstrass sigma functions. Explicit projections
and initial-data maps connect these modes to each target system.
A separate table locates established nonlinear-optical models in the
same hierarchy. Companion notebooks provide symbolic checks and numerical
comparisons. The notes are intended as worked examples for a course on
elliptic functions and their applications.

\end{abstract}

\section{Introduction}
\label{sec:introduction}

Several familiar elliptic-function systems can be obtained from a common
family of canonical Hamiltonians. The connection is made by choosing the
interaction weights and coefficients, selecting an invariant family of
initial data, and identifying suitable combinations of the canonical
variables. These steps distinguish the equations of the full Hamiltonian
system from the equations satisfied by a particular reduction or projection.

The examples considered here are the Jacobi elliptic functions, Euler top,
Duffing oscillator, Lagrange top, Dixon elliptic functions, and lemniscate
sine, cosine and exponential functions. The aim is to give the intermediate
calculations needed to follow each connection: the parameter restrictions,
the conserved quantities, the integration in Weierstrass sigma functions,
and the map back to the variables of the target system.

The systems and their elliptic solutions are well studied. The emphasis
here is their common presentation as specialisations and projections of
one canonical Hamiltonian, a viewpoint not usually developed in standard
treatments of the individual examples. The notes collect the steps needed
to follow that connection and could serve as worked examples for a course
on elliptic functions and their applications.

Much of the calculation is shared. The Jacobi functions, Euler top and
Duffing oscillator use a three-mode system on an invariant family where
the conjugate modes are proportional. The Lagrange top uses the same
three-mode interaction with linear terms retained. Dixon functions arise
by identifying three modes, while the lemniscate construction identifies
four. The last two systems also have weighted one-pair representations.
Table~\ref{tab:hierarchy} summarises these positions in the hierarchy.

The same hierarchy also contains established models of nonlinear optics.
Table~\ref{tab:optical-hierarchy} records these cases and references for
their Hamiltonian formulations and solutions. Those derivations are left
to the cited works; the detailed examples here focus on classical
mechanics and elliptic functions.

We first specify the Hamiltonian and conventions. The elliptic identities
and common three-mode sigma solution will then provide the groundwork for
the individual examples. Each example proceeds from its place in the
hierarchy to its solution and initial-data map. Companion notebooks carry
out symbolic checks and compare numerical evaluations of the analytic
solutions with independent integrations of the differential equations.

\section{The Hamiltonian hierarchy}
\label{sec:hierarchy}

\subsection{Canonical variables and equations}

Let $u_j(z),v_j(z)$, $j=1,\ldots,N$, be complex canonical pairs, and write
$x_j=u_jv_j$. We call $u_j,v_j$ modes and $x_j$ a modal power. The two
members of a canonical pair are independent variables: $v_j$ denotes the
Hamiltonian conjugate of $u_j$, rather than its complex conjugate. A
relation such as $v_j=\overline{u_j}$ is imposed only when it is appropriate
to a particular real solution.

For positive integer weights $\beta_j$ and constant complex coefficients,
consider
\begin{equation}
\boxed{\begin{aligned}
H(\boldsymbol u,\boldsymbol v)
  ={}&c\left(\prod_{m=1}^N u_m^{\beta_m}
             +\prod_{m=1}^N v_m^{\beta_m}\right)-a_0
       -\sum_{j=1}^N a_j u_jv_j\\
     &-\frac12\sum_{j,k=1}^N a_{j,k}u_jv_ju_kv_k,
       \qquad a_{j,k}=a_{k,j}.
\end{aligned}}
\label{eq:hierarchy-hamiltonian}
\end{equation}
Hamilton's equations use the convention
\begin{equation}
u_j'=\frac{\partial H}{\partial v_j},\qquad
v_j'=-\frac{\partial H}{\partial u_j},
\label{eq:hamilton-convention}
\end{equation}
where a prime denotes differentiation with respect to $z$. Explicitly,
\begin{align}
u_j'&=-\left(a_j+\sum_{k=1}^N a_{j,k}x_k\right)u_j
       +c\beta_j v_j^{\beta_j-1}
          \prod_{\substack{m=1\\m\ne j}}^N v_m^{\beta_m},
\notag\\
v_j'&=\left(a_j+\sum_{k=1}^N a_{j,k}x_k\right)v_j
       -c\beta_j u_j^{\beta_j-1}
          \prod_{\substack{m=1\\m\ne j}}^N u_m^{\beta_m}.
\label{eq:hierarchy-equations}
\end{align}
The product over an empty index set is one. These polynomial expressions
are valid at zero modes, including the initial zero of the Jacobi sine.

\subsection{Energy and restrictions on the modes}

The Hamiltonian is conserved. We derive
\eqref{eq:hierarchy-equations} before restricting to the level $H=0$.
This convention selects the additive constant
\begin{align}
a_0={}&c\left(\prod_m u_m(0)^{\beta_m}
                   +\prod_m v_m(0)^{\beta_m}\right)
       -\sum_j a_jx_j(0)
\notag\\[-2pt]
&\hspace{12mm}-\frac12\sum_{j,k}a_{j,k}x_j(0)x_k(0).
\label{eq:energy-offset}
\end{align}
Changing $a_0$ does not change the vector field, so an arbitrary conserved
energy value can be absorbed into this offset. In particular, $H=0$ does
not require either interaction product to vanish.

An initial-data restriction, such as proportional or equal modes, must
be preserved by the differential equations. Once this has been checked,
the restriction defines an invariant family of solutions. A projection
then expresses the variables of a target system in terms of these modes.
Such a projection need not be an invertible canonical coordinate change.
We specify the initial-data map and independent variable in each case;
the examples below use $z$ directly, with $z=t$ for the tops.

Equal-mode reductions also require attention to the Hamiltonian
normalisation. If $M$ pairs are identified as $u_j=u$, $v_j=v$, the
equations are first derived for the $M$ independent pairs and then
restricted. If their restricted Hamiltonian is $M H_1(u,v)$, the
one-pair Hamiltonian generating the same motion in $z$ is $H_1$.
Differentiating the restricted expression as a one-pair Hamiltonian
without this factor would multiply the vector field by $M$.

\subsection{Conserved power differences}

Multiplying the two mode equations by $v_j$ and $u_j$ respectively gives
\begin{equation}
x_j'=c\beta_j\left(\prod_m v_m^{\beta_m}
                         -\prod_m u_m^{\beta_m}\right).
\label{eq:modal-power-equation}
\end{equation}
Thus the linear and quadratic power terms cancel from $x_j'$, and
\begin{equation}
\beta_k x_j-\beta_j x_k=\text{constant}.
\label{eq:power-differences}
\end{equation}
These constants reduce the modal powers to one scalar variable. For
example, when $N=3$, $\beta_j=1$ and $v_j=-u_j$, they become the
conserved differences $u_j^2-u_k^2$ used in the Jacobi, Euler and Duffing
constructions. Elliptic solutions arise when the resulting scalar
equation has a cubic or quartic polynomial on its right-hand side;
repeated-root cases require the corresponding limiting solutions.

Define that scalar variable as the negative total modal power divided by
the sum of the weights,
\begin{equation}
\rho=-\frac{\sum_j u_jv_j}{\sum_j\beta_j}.
\label{eq:hierarchy-rho-definition}
\end{equation}
Equation~\eqref{eq:modal-power-equation} then gives
\begin{equation}
\rho'=c\left(\prod_m u_m^{\beta_m}-\prod_m v_m^{\beta_m}\right),
\qquad (u_jv_j)'=-\beta_j\rho'.
\label{eq:hierarchy-rho-derivative}
\end{equation}
Consequently the conserved powers take the form
\begin{equation}
u_jv_j=\gamma_j-\beta_j\rho,\qquad
\gamma_j=u_j(0)v_j(0)+\beta_j\rho(0),\qquad
\sum_j\gamma_j=0.
\label{eq:hierarchy-rho-gamma}
\end{equation}
This coordinate and these constants will be retained in the scalar
reduction and reconstruction of the modes.

\begin{table}[t]
\centering
\small
\renewcommand{\arraystretch}{1.2}
\begin{tabularx}{\textwidth}{@{}p{0.19\textwidth}p{0.18\textwidth}Y@{}}
\toprule
System & Modes and weights & Specialisation and map\\
\midrule
Jacobi functions
& $N=3$, $\beta_j=1$
& $a_j=a_{j,k}=0$, $v_j=-u_j$; choose initial amplitudes and rescale to
  $\mathrm{sn},\mathrm{cn},\mathrm{dn}$.\\
Euler top
& $N=3$, $\beta_j=1$
& The same proportional-mode family; a constant scaling gives the body
  angular momentum.\\
Duffing oscillator
& $N=3$, $\beta_j=1$
& The same family with a fixed power-difference combination; displacement
  is proportional to one mode and velocity to a product of two.\\
Lagrange top
& $N=3$, $\beta_j=1$
& $a_{j,k}=0$; choose the $a_j$ and initial data to project the modes to
  angular momentum and the vertical unit vector.\\
Dixon functions
& $N=1$, $\beta_1=3$
& $a_{1,1}=0$, with the linear term retained; equivalently, identify three
  modes of a system with $\beta_j=1$.\\
Lemniscate
& $N=1$, $\beta_1=4$
& Retain linear and quadratic power terms; equivalently, identify four
  modes. Set $u=\mathrm{cl}+i\,\mathrm{sl}$,
  $v=\mathrm{cl}-i\,\mathrm{sl}$.\\
\bottomrule
\end{tabularx}
\caption{The examples and their positions in the hierarchy. The coupling,
remaining coefficients and initial conditions are fixed in the individual
derivations. Weighted one-pair forms use the Hamiltonian normalisation
described above.}
\label{tab:hierarchy}
\end{table}

The elliptic constructions are local: square roots, logarithms and inverse
elliptic functions are taken on compatible branches, and displayed ratios
are used where their denominators are nonzero. Initial zeros are handled
by regular formulas or limits. We reserve $\beta_j$ for the hierarchy
weights throughout. In the Lagrange-top example, the gravity coefficient
will be denoted by $B=mg\ell$.

\FloatBarrier
\subsection{Nonlinear-optical context}
\label{sec:optical-context}

Continuous-wave and quasi-continuous-wave nonlinear optics provides a
physical setting for the hierarchy. When temporal derivatives can be
neglected, resonant wave mixing and coherent coupling are described by
ordinary differential equations for complex mode envelopes, with $z$
representing propagation distance. The interaction products in
\eqref{eq:hierarchy-hamiltonian} describe mode conversion; the linear
and quadratic modal-power terms encode phase mismatch, detuning and
nonlinear phase modulation.

For the cases in Table~\ref{tab:optical-hierarchy}, suitable coefficients,
canonical envelope scalings and physical restrictions give exact
Hamiltonian representations of the stated coupled-mode models.
The weights record the multiplicities of modes in an interaction, so
degenerate mixing processes occupy weighted members of the same family.
The cited works give the model-specific normalisations, derivations and
elliptic solutions. In particular, the three-wave and polarisation
systems are treated in \cite{heskethGeneralComplexEnvelope2015},
four-wave mixing in \cite{heskethFWMWeierstrassElliptic2026}, and
coherent couplers and their connection to degenerate four-wave mixing
in \cite{heskethCompleteWeierstrassElliptic2026}.

\begin{table}[!htbp]
\centering
\small
\renewcommand{\arraystretch}{1.25}
\begin{tabularx}{\textwidth}{@{}p{0.20\textwidth}Y@{}}
\toprule
Modes and weights & Nonlinear-optical model and references\\
\midrule
$N=4$, $\beta_j=1$
& Four-wave mixing in a cubic nonlinear medium
\cite{heskethFWMWeierstrassElliptic2026,odzijewiczIntegrableClassicalQuantum2020,
stolenParametricAmplificationFrequency1982,chenFourphotonParametricMixing1989,
chenFourwaveMixingOptical1989,agrawalNonlinearFiberOptics2019}.\\
$N=3$, $\boldsymbol\beta=(1,1,2)$
& Degenerate four-wave mixing in a cubic nonlinear medium
\cite{heskethCompleteWeierstrassElliptic2026,agrawalNonlinearFiberOptics2019}.\\
$N=3$, $\beta_j=1$
& Three-wave mixing in a quadratic nonlinear medium; $a_{j,k}=0$,
with linear terms retained
\cite{heskethGeneralComplexEnvelope2015,armstrongInteractionsLightWaves1962,
odzijewiczIntegrabilityCorrespondenceClassical2018}.\\
$N=2$, $\boldsymbol\beta=(2,2)$
& Orthogonal linearly polarised modes in a cubic nonlinear medium
\cite{heskethGeneralComplexEnvelope2015,agrawalNonlinearFiberOptics2019}.\\
$N=2$, $\beta_j=1$
& Symmetric and asymmetric coherent couplers in a cubic nonlinear medium,
including Hermitian and parity-time-symmetric cases
\cite{heskethCompleteWeierstrassElliptic2026,jensenNonlinearCoherentCoupler1982}.\\
$N=2$, $\boldsymbol\beta=(2,1)$
& Degenerate three-wave mixing (two distinct waves) in a quadratic
nonlinear medium; $a_{j,k}=0$, with linear terms retained
\cite{heskethGeneralComplexEnvelope2015,armstrongInteractionsLightWaves1962}.\\
\bottomrule
\end{tabularx}
\caption{Nonlinear-optical cases of the canonical Hamiltonian hierarchy.
Each row specifies the mode count and interaction weights; the remaining
coefficients and physical envelope identifications are model dependent
and are given in the cited works.}
\label{tab:optical-hierarchy}
\end{table}

These optical cases supply context for the common Hamiltonian structure.
Their derivations are not repeated here: the following sections develop
the classical-mechanical and elliptic-function examples, retaining the
same scalar reduction and sigma-function reconstruction.
\FloatBarrier

\section{Elliptic functions and identities}
\label{sec:elliptic-identities}

We collect the identities used to integrate the mode equations and compare
their solutions. Our conventions are the standard Weierstrass
normalisations; definitions, addition identities and periodicity formulas
can be found in \cite[\S\S23.2, 23.3 and 23.10]{DLMF}.

\subsection{The elliptic curve and its half-periods}

For a nonsingular pair of invariants $g_2,g_3$, define
\begin{equation}
\Delta=g_2^3-27g_3^2\ne0.
\label{eq:elliptic-discriminant}
\end{equation}
The Weierstrass function satisfies
\begin{equation}
\wp'(z)^2=4\wp(z)^3-g_2\wp(z)-g_3,
\qquad \wp''(z)=6\wp(z)^2-\frac{g_2}{2}.
\label{eq:weierstrass-equation}
\end{equation}
Choose generating half-periods $\omega_1,\omega_3$ with
$\operatorname{Im}(\omega_3/\omega_1)>0$. The period lattice is
\begin{equation}
\mathbb L=\{2n\omega_1+2l\omega_3:n,l\in\mathbb Z\}.
\label{eq:period-lattice}
\end{equation}
We use the representative $\omega_2=\omega_1+\omega_3$ for the third
nonzero half-period. Put $e_j=\wp(\omega_j)$ and
$\eta_j=\zeta(\omega_j)$. Then
\begin{equation}
\wp'(\omega_j)=0,\quad
e_1+e_2+e_3=0,\quad
4w^3-g_2w-g_3=4\prod_{j=1}^3(w-e_j).
\label{eq:half-period-roots}
\end{equation}
The labels $e_j$ refer to the chosen half-periods; an ordering of real
roots is imposed only when needed. Unless parameters are displayed,
$\wp(z),\zeta(z),\sigma(z)$ in an identity share the same invariants.

The logarithmic derivative relations and parity conventions are
\begin{align}
\zeta(z)&=\frac{\sigma'(z)}{\sigma(z)},&
\zeta'(z)&=-\wp(z),
\label{eq:elliptic-derivatives}\\
\wp(-z)&=\wp(z),&
\wp'(-z)&=-\wp'(z),\notag\\
\zeta(-z)&=-\zeta(z),&
\sigma(-z)&=-\sigma(z).
\label{eq:elliptic-parity}
\end{align}
Near the origin, $\sigma(z)=z+O(z^5)$,
$\zeta(z)=z^{-1}+O(z^3)$ and $\wp(z)=z^{-2}+O(z^2)$.
These normalisations fix the constants in the sigma formulas below.

\subsection{Product, addition and duplication formulas}

The sigma product identity is
\begin{equation}
\frac{\sigma(X+Y)\sigma(X-Y)}{\sigma(X)^2\sigma(Y)^2}
 =\wp(Y)-\wp(X).
\label{eq:sigma-product}
\end{equation}
It recovers a modal power from a pair of sigma ratios. To integrate the
individual modes, we use
\begin{equation}
\zeta(X+Y)-\zeta(X)-\zeta(Y)
 =\frac{\wp'(X)-\wp'(Y)}{2[\wp(X)-\wp(Y)]}.
\label{eq:zeta-addition}
\end{equation}
Replacing $Y$ by $-Y$ and using parity gives the corresponding formula
for $\zeta(X-Y)$. Together with
\eqref{eq:elliptic-derivatives}, this turns rational expressions in
$\wp,\wp'$ into logarithmic sigma derivatives.

The addition and duplication identities needed for special elliptic
points are
\begin{align}
\wp(X+Y)&=-\wp(X)-\wp(Y)
 +\frac14\left(\frac{\wp'(X)-\wp'(Y)}{\wp(X)-\wp(Y)}\right)^2,
\label{eq:wp-addition}\\
\wp(2Y)&=-2\wp(Y)+\frac14\left(\frac{\wp''(Y)}{\wp'(Y)}\right)^2,
\label{eq:wp-duplication}\\
\zeta(2Y)&=2\zeta(Y)+\frac{\wp''(Y)}{2\wp'(Y)},
\label{eq:zeta-duplication}\\
\wp'(Y)&=-\frac{\sigma(2Y)}{\sigma(Y)^4}.
\label{eq:sigma-doubling}
\end{align}
Formulas with vanishing denominators are interpreted through appropriate
limits. In particular, half-periods are specified directly by
\eqref{eq:half-period-roots}.

\subsection{Quasi-periodicity and choice of representatives}

For $\Omega=n\omega_1+l\omega_3$ and
$E=n\eta_1+l\eta_3$, with integers $n,l$,
\begin{align}
\wp(z+2\Omega)&=\wp(z),\notag\\
\zeta(z+2\Omega)&=\zeta(z)+2E,
\label{eq:zeta-quasiperiodicity}\\
\sigma(z+2\Omega)&=(-1)^{n+l+nl}
                 e^{2E(z+\Omega)}\sigma(z).
\label{eq:sigma-quasiperiodicity}
\end{align}
For the chosen representatives,
\begin{equation}
\eta_2=\eta_1+\eta_3,\qquad
\eta_1\omega_3-\eta_3\omega_1=\frac{\pi i}{2}.
\label{eq:legendre-relation}
\end{equation}
Although changing an elliptic point by a lattice period does not change
its $\wp$ or $\wp'$ value, it changes its sigma and zeta factors.
The associated exponential and amplitude constants must be changed
consistently. An inverse-$\wp$ prescription therefore specifies both
coordinates $(\wp(Y),\wp'(Y))$, together with compatible representatives.

\section{The common three-mode sigma solution}
\label{sec:three-mode-solution}

\subsection{The scalar coordinate and conserved powers}

Set $N=3$, $\beta_j=1$, $c=1$ and $a_{j,k}=0$ in
\eqref{eq:hierarchy-hamiltonian}. The Hamiltonian and equations are
\begin{align}
H_3&=u_1u_2u_3+v_1v_2v_3-a_0-\sum_{j=1}^3a_j u_jv_j,
\label{eq:three-mode-hamiltonian}\\
u_j'&=-a_ju_j+v_kv_l,\qquad
v_j'=a_jv_j-u_ku_l,
\quad \{j,k,l\}=\{1,2,3\}.
\label{eq:three-mode-equations}
\end{align}
Define the scalar coordinate as the negative mean modal power:
\begin{equation}
\rho=-\frac13\sum_{j=1}^3u_jv_j.
\label{eq:three-mode-rho-definition}
\end{equation}
Since each modal power has derivative $v_1v_2v_3-u_1u_2u_3$,
\begin{equation}
\rho'=u_1u_2u_3-v_1v_2v_3,\qquad
(u_jv_j)'=-\rho'.
\label{eq:three-mode-rho-derivative}
\end{equation}
Integration gives
\begin{equation}
\boxed{u_jv_j=\gamma_j-\rho,\qquad
       \sum_{j=1}^3\gamma_j=0,}
\qquad \gamma_j=u_j(0)v_j(0)+\rho(0).
\label{eq:three-mode-rho-gamma}
\end{equation}
Thus all three modal powers are expressed in terms of $\rho$, with the
constants $\gamma_j$ fixed by the initial data.

On $H_3=0$, the sum of the cubic mode products is
$a_0+\sum_j a_j(\gamma_j-\rho)$. Combining this with their difference
\eqref{eq:three-mode-rho-derivative} gives
\begin{align}
u_1u_2u_3&=\frac12\left[a_0+\sum_{j=1}^3a_j(\gamma_j-\rho)+\rho'\right],
\notag\\
v_1v_2v_3&=\frac12\left[a_0+\sum_{j=1}^3a_j(\gamma_j-\rho)-\rho'\right].
\label{eq:three-mode-products-rho}
\end{align}
Multiplying these two relations yields the scalar equation
\begin{equation}
\boxed{\rho'^2=
 \left[a_0+\sum_{j=1}^3a_j(\gamma_j-\rho)\right]^2
 -4\prod_{j=1}^3(\gamma_j-\rho).}
\label{eq:three-mode-scalar-cubic}
\end{equation}

\subsection{Solving for \texorpdfstring{$\rho$}{rho}}

Write $b_1=a_1+a_2+a_3$. Since $\sum_j\gamma_j=0$, the right-hand side
of \eqref{eq:three-mode-scalar-cubic} has leading terms
$4\rho^3+b_1^2\rho^2$. The substitution
$\rho=w-b_1^2/12$ therefore removes the quadratic term and gives
\begin{equation}
w'^2=4w^3-g_2w-g_3.
\label{eq:three-mode-weierstrass-equation}
\end{equation}
The invariants obtained by coefficient comparison are
\begin{align}
g_2={}&\frac{b_1^4}{12}
 -4\sum_{j<k}\gamma_j\gamma_k
 +2b_1\left(a_0+\sum_j a_j\gamma_j\right),\notag\\
g_3={}&-\frac{b_1^6}{216}
 +\frac{b_1^2}{3}\sum_{j<k}\gamma_j\gamma_k
 -\frac{b_1^3}{6}\left(a_0+\sum_j a_j\gamma_j\right)
\notag\\
 &-\left(a_0+\sum_j a_j\gamma_j\right)^2
 +4\gamma_1\gamma_2\gamma_3.
\label{eq:three-mode-invariants}
\end{align}
In the nonsingular, nonconstant case, the scalar solution is
\begin{equation}
\boxed{\rho(z)=\wp(z-z_0;g_2,g_3)-\frac{b_1^2}{12}.}
\label{eq:three-mode-rho-solution}
\end{equation}
Its initial point is fixed by
\begin{align}
\wp(-z_0)&=\rho(0)+\frac{b_1^2}{12},\notag\\
\wp'(-z_0)&=\rho'(0)
 =\prod_{j=1}^3u_j(0)-\prod_{j=1}^3v_j(0).
\label{eq:three-mode-initial-point}
\end{align}
Both coordinates are needed to retain the direction of motion.
Constant solutions are treated separately, and repeated-root curves
require the corresponding limiting formulas.

\subsection{Logarithmic equations for the individual modes}

Divide \eqref{eq:three-mode-equations} by $u_j$ or $v_j$, then use
\eqref{eq:three-mode-rho-gamma} and \eqref{eq:three-mode-products-rho}.
This gives the logarithmic derivatives entirely in terms of $\rho$:
\begin{align}
\frac{d\log u_j}{dz}
 &=-a_j+
 \frac{a_0+\sum_{k=1}^3a_k(\gamma_k-\rho)-\rho'}
      {2(\gamma_j-\rho)},\notag\\
\frac{d\log v_j}{dz}
 &=a_j-
 \frac{a_0+\sum_{k=1}^3a_k(\gamma_k-\rho)+\rho'}
      {2(\gamma_j-\rho)}.
\label{eq:three-mode-logarithmic-rho}
\end{align}
Once \eqref{eq:three-mode-rho-solution} is known, these equations
reconstruct the individual modes by quadrature.

To carry out the integration in sigma functions, introduce elliptic
points $h_j=\mu_j-z_0$ satisfying
\begin{align}
\wp(h_j)&=\gamma_j+\frac{b_1^2}{12},\notag\\
\wp'(h_j)&=a_0+\sum_{k=1}^3a_k\gamma_k-b_1\gamma_j.
\label{eq:three-mode-distinguished-points}
\end{align}
Their coordinates satisfy the elliptic equation with invariants
\eqref{eq:three-mode-invariants}. Equations
\eqref{eq:three-mode-rho-gamma} and \eqref{eq:three-mode-rho-solution}
then give
\begin{equation}
u_jv_j=\wp(h_j)-\wp(z-z_0).
\label{eq:three-mode-powers}
\end{equation}
Substituting the same expressions into
\eqref{eq:three-mode-logarithmic-rho} yields
\begin{align}
\frac{d\log u_j}{dz}
 &=-a_j+\frac{b_1}{2}
   +\frac{\wp'(z-z_0)-\wp'(h_j)}
          {2[\wp(z-z_0)-\wp(h_j)]},\notag\\
\frac{d\log v_j}{dz}
 &=a_j-\frac{b_1}{2}
   +\frac{\wp'(z-z_0)+\wp'(h_j)}
          {2[\wp(z-z_0)-\wp(h_j)]}.
\label{eq:three-mode-logarithmic-equations}
\end{align}
The zeta addition identity \eqref{eq:zeta-addition} converts the first
fraction into
$\zeta(z-z_0+h_j)-\zeta(z-z_0)-\zeta(h_j)$. Replacing $h_j$ by $-h_j$
gives the second fraction. Both logarithmic equations now integrate
using $\zeta=(\log\sigma)'$.

\subsection{Sigma solutions and initial-data constants}

With $h_j=\mu_j-z_0$, the resulting solutions are
\begin{equation}
\boxed{\begin{aligned}
u_j(z)&=\epsilon_j
 \frac{\sigma(z-2z_0+\mu_j)}
      {\sigma(z-z_0)\sigma(\mu_j-z_0)}
 e^{z[-\zeta(\mu_j-z_0)-a_j+b_1/2]},\\
v_j(z)&=\frac1{\epsilon_j}
 \frac{\sigma(z-\mu_j)}
      {\sigma(z-z_0)\sigma(\mu_j-z_0)}
 e^{z[\zeta(\mu_j-z_0)+a_j-b_1/2]}.
\end{aligned}}
\label{eq:three-mode-sigma-solution}
\end{equation}
Their product recovers $u_jv_j=\gamma_j-\rho$ through
\eqref{eq:sigma-product}. If $v_j(0)\ne0$, its initial value fixes
\begin{equation}
\epsilon_j=\frac{\sigma(-\mu_j)}
 {v_j(0)\sigma(-z_0)\sigma(\mu_j-z_0)}.
\label{eq:three-mode-epsilon-v}
\end{equation}
Alternatively, if $u_j(0)\ne0$,
\begin{equation}
\epsilon_j=\frac{u_j(0)\sigma(-z_0)\sigma(\mu_j-z_0)}
 {\sigma(-2z_0+\mu_j)}.
\label{eq:three-mode-epsilon-u}
\end{equation}
At an initial zero, normalise the first nonzero derivative using
\eqref{eq:three-mode-equations}, or use a regular reference point.

The coupled product relations \eqref{eq:three-mode-products-rho} also
require
\begin{equation}
\epsilon_1\epsilon_2\epsilon_3
 =-\exp\left[z_0\left(\sum_{j=1}^3\zeta(\mu_j-z_0)
                         -\frac{b_1}{2}\right)\right].
\label{eq:three-mode-amplitude-product}
\end{equation}
Indeed, as $Z=z-z_0\to0$, $\rho'\sim-2Z^{-3}$ and the first product
in \eqref{eq:three-mode-products-rho} has leading term $-Z^{-3}$.
The three sigma expressions have this coefficient precisely when
\eqref{eq:three-mode-amplitude-product} holds. The elliptic points and
amplitudes are fixed together from the full initial modes, using
consistent period representatives.

\section{Jacobi elliptic functions}
\label{sec:jacobi}

Jacobi elliptic functions extend the familiar sine and cosine to the
inversion of elliptic integrals. Their development includes Jacobi's
work of 1827; the notation $\mathrm{sn},\mathrm{cn},\mathrm{dn}$ was
introduced by Gudermann in 1838 \cite[\S22.1]{DLMF}.
They provide a natural language for nonlinear oscillations and rigid-body
motion. Here they also give a first example of how the hierarchy's
general sigma solution simplifies when its distinguished points are
half-periods.

\subsection{The invariant family and its scalar solution}

In the three-mode system \eqref{eq:three-mode-equations}, set $a_j=0$
and choose $v_j(0)=-u_j(0)$. On $v_j=-u_j$ the derivatives of
$u_j+v_j$ vanish, so the restriction is preserved. The two cubic
products cancel, and $H_3=0$ fixes $a_0=0$. Thus
\begin{equation}
u_1'=u_2u_3,\qquad u_2'=u_3u_1,\qquad u_3'=u_1u_2,
\qquad v_j=-u_j.
\label{eq:jacobi-reduced-modes}
\end{equation}
Take $0<m<1$ and the initial modes
\begin{equation}
(u_1,u_2,u_3)(0)=(0,i\sqrt m,i).
\label{eq:jacobi-initial-modes}
\end{equation}
We use the Jacobi parameter $m$, rather than the modulus $\sqrt m$.

Retain the coordinate \eqref{eq:three-mode-rho-definition} and constants
\eqref{eq:three-mode-rho-gamma}. Since $u_jv_j=-u_j^2$,
\begin{align}
\rho&=\frac13\sum_j u_j^2,& \rho(0)&=-\frac{1+m}{3},\notag\\
\gamma_1&=-\frac{1+m}{3},&
\gamma_2&=\frac{2m-1}{3},&
\gamma_3&=\frac{2-m}{3}.
\label{eq:jacobi-rho-gamma}
\end{align}
In particular, $u_j^2=\rho-\gamma_j$ and
$\rho'=2u_1u_2u_3$. The scalar equation
\eqref{eq:three-mode-scalar-cubic} becomes
\begin{equation}
\rho'^2=4\prod_{j=1}^3(\rho-\gamma_j)
       =4\rho^3-g_2\rho-g_3,
\label{eq:jacobi-rho-cubic}
\end{equation}
with
\begin{equation}
g_2=\frac43(m^2-m+1),\qquad
g_3=\frac4{27}(m-2)(m+1)(2m-1).
\label{eq:jacobi-invariants}
\end{equation}
Here $b_1=0$, so the common scalar solution is simply
$\rho(z)=\wp(z-z_0)$. For the standard ordering of the three real
roots, $\gamma_1=e_3$, $\gamma_2=e_2$, $\gamma_3=e_1$.
Their difference $e_1-e_3=1$ fixes the scale of the half-periods as
\begin{equation}
\omega_1=K(m),\qquad \omega_3=iK(1-m),\qquad
K(m)=\int_0^{\pi/2}\frac{d\theta}{\sqrt{1-m\sin^2\theta}}.
\label{eq:jacobi-half-periods}
\end{equation}
These period relations are the usual Jacobi--Weierstrass
normalisation \cite[\S23.6(ii)]{DLMF}. The initial point satisfies
$\wp(-z_0)=e_3$ and $\wp'(-z_0)=0$, allowing the choice
\begin{equation}
z_0=\omega_3,\qquad \rho(z)=\wp(z-\omega_3).
\label{eq:jacobi-rho-solution}
\end{equation}

\subsection{The half-period sigma factors}

For these parameters, the logarithmic equations
\eqref{eq:three-mode-logarithmic-rho} reduce to
\begin{equation}
\frac{d\log u_j}{dz}
 =\frac{d\log v_j}{dz}
 =-\frac{\rho'}{2(\gamma_j-\rho)}.
\label{eq:jacobi-logarithmic-rho}
\end{equation}
The distinguished points $h_j=\mu_j-z_0$ of
\eqref{eq:three-mode-distinguished-points} satisfy
$\wp(h_j)=\gamma_j$ and $\wp'(h_j)=0$. A convenient set of
representatives is
\begin{equation}
h_1=\omega_3,\qquad
h_2=\omega_1+\omega_3,\qquad h_3=\omega_1.
\label{eq:jacobi-distinguished-points}
\end{equation}
Substitute \eqref{eq:jacobi-rho-solution} into
\eqref{eq:jacobi-logarithmic-rho} and use
\eqref{eq:zeta-addition}:
\begin{equation}
\frac{d\log u_j}{dz}
 =\frac{\wp'(z-z_0)}{2[\wp(z-z_0)-\wp(h_j)]}
 =\zeta(z-z_0+h_j)-\zeta(z-z_0)-\zeta(h_j).
\label{eq:jacobi-logarithmic-zeta}
\end{equation}
The sigma solution is therefore the half-period specialisation of
\eqref{eq:three-mode-sigma-solution}:
\begin{align}
F_j(z)&=\frac{\sigma(z-z_0+h_j)}{\sigma(z-z_0)\sigma(h_j)}
                     e^{-z\zeta(h_j)},\notag\\
u_j(z)&=\epsilon_jF_j(z),\qquad v_j(z)=-u_j(z).
\label{eq:jacobi-mode-sigma}
\end{align}
For $j=2,3$, set $\epsilon_j=u_j(0)/F_j(0)$.
The first mode has $F_1(0)=u_1(0)=0$, so its initial slope is used
instead. Equations \eqref{eq:jacobi-reduced-modes} and
\eqref{eq:jacobi-initial-modes} give $u_1'(0)=-\sqrt m$, while
\begin{equation}
F_1'(0)=-\frac{1}{\sigma(\omega_3)^2},\qquad
\epsilon_1=\sqrt m\,\sigma(\omega_3)^2.
\label{eq:jacobi-zero-mode-normalisation}
\end{equation}
Thus the initial zero is handled without dividing by a vanishing mode.
The constants are fixed by the coupled equations and their initial data,
including the product condition \eqref{eq:three-mode-amplitude-product}.

\subsection{Identification with the Jacobi functions}

Define
\begin{equation}
s=-\frac{u_1}{\sqrt m},\qquad
c=-\frac{iu_2}{\sqrt m},\qquad d=-iu_3.
\label{eq:jacobi-projection}
\end{equation}
Substituting \eqref{eq:jacobi-reduced-modes} gives
\begin{equation}
s'=cd,\qquad c'=-sd,\qquad d'=-msc,
\qquad (s,c,d)(0)=(0,1,1).
\label{eq:jacobi-initial-value-system}
\end{equation}
These are the standard differential equations and initial values for
$\mathrm{sn},\mathrm{cn},\mathrm{dn}$
\cite[\S22.13(i)]{DLMF}, expressed using $m=k^2$. Consequently
\begin{equation}
u_1=-\sqrt m\,\mathrm{sn}(z,m),\qquad
u_2=i\sqrt m\,\mathrm{cn}(z,m),\qquad
u_3=i\,\mathrm{dn}(z,m).
\label{eq:jacobi-canonical-modes}
\end{equation}
The sign of $u_1$ is fixed by $u_1'(0)=-\sqrt m$ and
$\mathrm{sn}'(0,m)=1$. The powers
$u_j^2=\rho-\gamma_j$ also give
\begin{equation}
\mathrm{sn}^2(z,m)+\mathrm{cn}^2(z,m)=1,\qquad
m\,\mathrm{sn}^2(z,m)+\mathrm{dn}^2(z,m)=1.
\label{eq:jacobi-square-identities}
\end{equation}

Write $\eta_j=\zeta(\omega_j)$. Applying
\eqref{eq:sigma-quasiperiodicity} to the factors in
\eqref{eq:jacobi-mode-sigma}, and using
$\zeta(\omega_1+\omega_3)=\eta_1+\eta_3$, gives the explicit ratios
\begin{equation}
\boxed{\begin{aligned}
\mathrm{sn}(z,m)
 &=-\frac{\sigma(\omega_3)\sigma(z)}{\sigma(z-\omega_3)}
       e^{-z\eta_3},\\
\mathrm{cn}(z,m)
 &=\frac{\sigma(\omega_3)\sigma(z-\omega_1)}
         {\sigma(\omega_1)\sigma(z-\omega_3)}
       e^{z(\eta_1-\eta_3)},\\
\mathrm{dn}(z,m)
 &=\frac{\sigma(\omega_3)\sigma(z-\omega_1-\omega_3)}
         {\sigma(\omega_1+\omega_3)\sigma(z-\omega_3)}
       e^{z\eta_1}.
\end{aligned}}
\label{eq:jacobi-sigma-ratios}
\end{equation}
For classical treatments of these relations between Jacobi functions and
Weierstrass sigma functions, see Daniels \cite{Daniels1883,Daniels1884}.
For example, the first ratio follows directly from $h_1=z_0=\omega_3$
and \eqref{eq:jacobi-zero-mode-normalisation}. For the second and third,
shift their sigma numerators by $2\omega_1$ and use the corresponding
initial value to fix the constant. The common denominator is nonzero
on the real axis for $0<m<1$. The cases $m=0,1$ are obtained by limits.

\subsection{Numerical illustration}

\newcommand{\JacobiNativeError}{1.351\times 10^{-50}}
\newcommand{\JacobiIntegrationError}{2.506\times 10^{-14}}

\begin{figure}[!htbp]
\centering
\includegraphics[width=\textwidth]{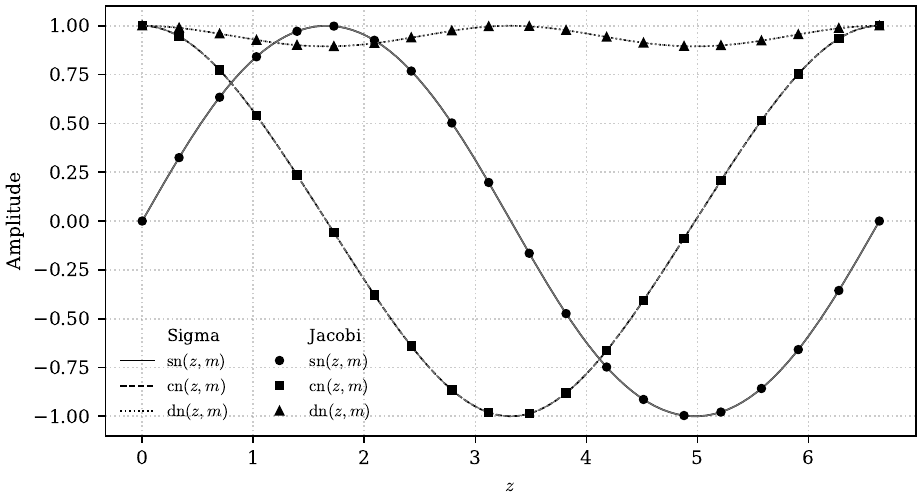}
\caption{Jacobi functions for $m=0.2$ on $0\le z\le4K(m)$.
Black lines are the sigma solutions projected from the $u_j$ modes;
grey lines give the equivalent projection from $v_j=-u_j$.
Circles, squares and triangles are independent evaluations of
$\mathrm{sn},\mathrm{cn},\mathrm{dn}$, respectively. The analytic
curves use 201 samples, with 20 markers per function.}
\label{fig:jacobi}
\end{figure}

Figure~\ref{fig:jacobi} uses $m=0.2$ and the initial modes
\eqref{eq:jacobi-initial-modes}. The projected canonical sigma solution
is compared with independent evaluations of the Jacobi functions. On
the plotted sample grid the maximum difference is
$\JacobiNativeError$. Independent integration of
\eqref{eq:jacobi-initial-value-system} gives a maximum difference
$\JacobiIntegrationError$. The analytic evaluations use 50-digit
arithmetic; the latter comparison also includes numerical integration
error. The companion notebook checks the six canonical equations and
the squared-function identities as well.

\FloatBarrier
\section{The Euler top}
\label{sec:euler-top}

The Euler top describes a rigid body rotating without an external torque.
Euler's systematic treatment of rigid-body motion appeared in his 1765
\emph{Theoria motus corporum solidorum seu rigidorum} \cite{Euler1765}.
Although the angular momentum is fixed in space, its components along the
body's principal axes generally vary. These components give a mechanical
interpretation of the same three-mode invariant family used for the Jacobi
functions: the moments of inertia enter through a constant projection,
while the common scalar motion remains elliptic.

\subsection{The invariant family and the mechanical projection}

In the hierarchy choose $N=3$, $\beta_j=1$, $c=1$ and
$a_j=a_{j,k}=0$. As in Section~\ref{sec:jacobi}, the initial restriction
$v_j(0)=-u_j(0)$ is preserved, and $H_3=0$ gives $a_0=0$.
The restricted canonical equations are
\begin{equation}
u_1'=u_2u_3,\qquad u_2'=u_3u_1,\qquad u_3'=u_1u_2,
\qquad v_j=-u_j.
\label{eq:euler-reduced-modes}
\end{equation}
Let $I_j$ be distinct principal moments of inertia and put
$\alpha_j=I_j^{-1}$. In body coordinates the angular-momentum components
$S_j$ obey Euler's equations
\cites[Chap.~I]{Audin1996}[Chap.~VI, section~69]{Whittaker1937}[\S2.2.4]{Holm2011}
\begin{equation}
\begin{aligned}
\dot S_1&=(\alpha_3-\alpha_2)S_2S_3,\\
\dot S_2&=(\alpha_1-\alpha_3)S_3S_1,\\
\dot S_3&=(\alpha_2-\alpha_1)S_1S_2.
\end{aligned}
\label{eq:euler-mechanical-equations}
\end{equation}
Choose square roots once and define
\begin{align}
p&=\sqrt{\alpha_3-\alpha_2},&
q&=\sqrt{\alpha_1-\alpha_3},&
r&=\sqrt{\alpha_2-\alpha_1},\notag\\
d_1&=\frac1{qr},&d_2&=\frac1{rp},&d_3&=\frac1{pq}.
\label{eq:euler-scalings}
\end{align}
The projection and initial-data lift are
\begin{equation}
\boxed{S_j(t)=d_ju_j(t)=-d_jv_j(t),\qquad
u_j(0)=\frac{S_j(0)}{d_j},\quad v_j(0)=-\frac{S_j(0)}{d_j}.}
\label{eq:euler-projection}
\end{equation}
Here $z=t$, so no change of time is needed. For example,
$d_1/(d_2d_3)=p^2=\alpha_3-\alpha_2$, and hence
$\dot S_1=d_1u_2u_3=(\alpha_3-\alpha_2)S_2S_3$.
The other two equations follow cyclically. The canonical modes and the
constants $d_j$ can be complex even when all $S_j$ are real.

The kinetic energy and squared angular-momentum magnitude are
\begin{equation}
K_0=\frac12\sum_{j=1}^3\alpha_jS_j^2,\qquad
K_2=\sum_{j=1}^3S_j^2.
\label{eq:euler-mechanical-integrals}
\end{equation}
Their derivatives vanish in \eqref{eq:euler-mechanical-equations}:
the coefficients of $S_1S_2S_3$ cancel in each sum. Thus the motion
lies on the intersection of a constant-energy ellipsoid and a sphere
in angular-momentum space.

\subsection{The scalar coordinate and the sigma solution}

Keep the definitions of $\rho$ and $\gamma_j$ from
\eqref{eq:three-mode-rho-definition}--\eqref{eq:three-mode-rho-gamma}.
For the lifted initial data they read
\begin{equation}
\rho=\frac13\sum_j u_j^2,\qquad
\rho(0)=\frac13\sum_j\frac{S_j(0)^2}{d_j^2},\qquad
\gamma_j=\rho(0)-\frac{S_j(0)^2}{d_j^2}.
\label{eq:euler-rho-gamma}
\end{equation}
Consequently $\sum_j\gamma_j=0$, $u_j^2=\rho-\gamma_j$ and
$\rho'=2u_1u_2u_3$. The common scalar equation becomes
\begin{align}
\rho'^2&=4\prod_{j=1}^3(\rho-\gamma_j)
         =4\rho^3-g_2\rho-g_3,\notag\\
g_2&=-4(\gamma_1\gamma_2+\gamma_1\gamma_3+\gamma_2\gamma_3),
\qquad g_3=4\gamma_1\gamma_2\gamma_3.
\label{eq:euler-scalar-cubic}
\end{align}
For a nonsingular cubic,
\begin{equation}
\rho(t)=\wp(t-z_0),\qquad
\wp(-z_0)=\rho(0),\qquad
\wp'(-z_0)=2\prod_j\frac{S_j(0)}{d_j}.
\label{eq:euler-scalar-solution}
\end{equation}
Both coordinates of the initial elliptic point are needed: the derivative
fixes the direction of motion. All elliptic functions in this section
use the invariants in \eqref{eq:euler-scalar-cubic}.

The distinguished points $h_j=\mu_j-z_0$ satisfy
\begin{equation}
\wp(h_j)=\gamma_j,\qquad \wp'(h_j)=0.
\label{eq:euler-distinguished-points}
\end{equation}
They are therefore half-periods. Match each half-period to its value
$\gamma_j$; the mode labels need not follow the ordering of the real roots.
The logarithmic derivatives of both canonical modes reduce to
\begin{align}
\frac{d\log u_j}{dt}=\frac{d\log v_j}{dt}
&=-\frac{\rho'}{2(\gamma_j-\rho)}\notag\\
&=\zeta(t-z_0+h_j)-\zeta(t-z_0)-\zeta(h_j).
\label{eq:euler-logarithmic-equations}
\end{align}
The last equality is the zeta addition identity
\eqref{eq:zeta-addition} with $\wp'(h_j)=0$.
Integrating gives the same half-period factors as in
\eqref{eq:jacobi-mode-sigma}, now evaluated at the mechanical initial data:
\begin{equation}
F_j(t)=\frac{\sigma(t-z_0+h_j)}{\sigma(t-z_0)\sigma(h_j)}
       e^{-t\zeta(h_j)}.
\label{eq:euler-sigma-factors}
\end{equation}
Normalising and projecting yields
\begin{equation}
\boxed{u_j(t)=u_j(0)\frac{F_j(t)}{F_j(0)},\qquad
v_j(t)=-u_j(t),\qquad
S_j(t)=S_j(0)\frac{F_j(t)}{F_j(0)}.}
\label{eq:euler-sigma-solution}
\end{equation}
The initial derivative in \eqref{eq:euler-scalar-solution} and these
normalisations enforce the coupled sign condition
$u_1u_2u_3=\wp'(t-z_0)/2$. This information would be lost by choosing
three square roots of $\wp(t-z_0)-\gamma_j$ independently.

Formula \eqref{eq:euler-sigma-solution} assumes $F_j(0)\ne0$.
If an initial mode vanishes, its initial slope fixes the coefficient,
as in \eqref{eq:jacobi-zero-mode-normalisation}; equivalently one may
normalise at another regular point. Repeated roots of the scalar cubic
are treated by elliptic limits. Equal moments of inertia also make
\eqref{eq:euler-scalings} singular and require a different projection.

\subsection{Numerical illustration}

\newcommand{\EulerIntegrationError}{2.465\times 10^{-12}}
\newcommand{\EulerEnergyError}{8.231\times 10^{-49}}
\newcommand{\EulerMomentumError}{2.208\times 10^{-48}}

\begin{figure}[!htbp]
\centering
\includegraphics[width=\textwidth]{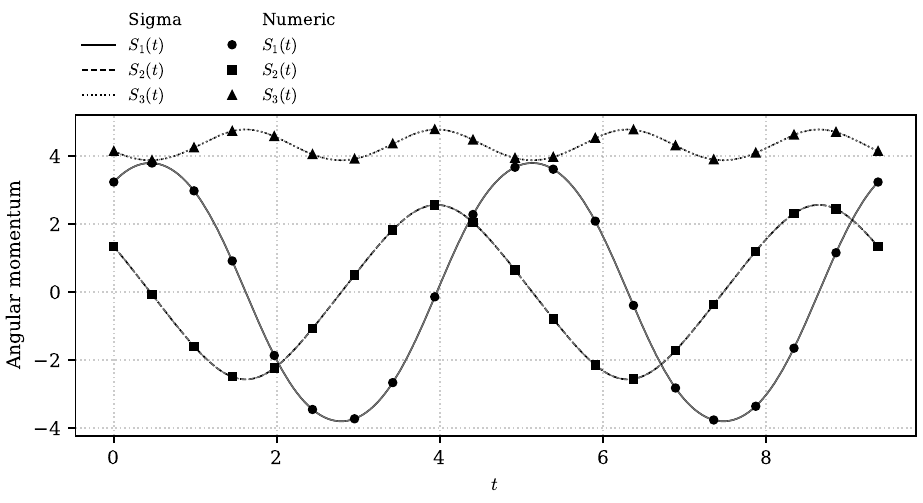}
\caption{Body angular momentum of the torque-free Euler top for
\eqref{eq:euler-numerical-data} on $0\le t\le|8\omega_1|$.
Black lines are the sigma solution projected from $u_j$; grey lines
give the equivalent projection from $-v_j$. Circles, squares and
triangles show independent numerical integration for $S_1,S_2,S_3$.
There are 201 analytic samples and 20 markers per component; the
integration uses 8000 fourth-order Runge--Kutta steps.}
\label{fig:euler}
\end{figure}

Take inverse moments and initial angular momentum
\begin{equation}
(\alpha_1,\alpha_2,\alpha_3)=(0.62,0.37,0.83),\qquad
\mathbf S(0)=(3.234,1.34,4.14).
\label{eq:euler-numerical-data}
\end{equation}
Figure~\ref{fig:euler} compares the projected sigma solution with an
independent integration of \eqref{eq:euler-mechanical-equations}.
The maximum componentwise difference on the plotted grid is
$\EulerIntegrationError$. The sigma evaluations use 50-digit arithmetic;
their maximum errors in $K_0$ and $K_2$ are
$\EulerEnergyError$ and $\EulerMomentumError$, respectively.
The companion notebook also checks the six canonical equations and
independently integrates the canonical modes.

\FloatBarrier
\section{The Duffing oscillator}
\label{sec:duffing}

The Duffing oscillator adds a cubic restoring force to the harmonic
oscillator. It takes its name from Georg Duffing, whose 1918 monograph
studied oscillations with a variable natural frequency \cite{Duffing1918}.
Here we consider the conservative, unforced hardening case, in which
the restoring force grows faster than linearly with displacement.
The connection with the hierarchy uses the same invariant three-mode
family as the Euler top, but projects one mode to displacement and a
product of two modes to velocity.

\subsection{The hierarchy and the oscillator projection}

Choose $N=3$, $\beta_j=1$, $c=1$ and $a_j=a_{j,k}=0$ in
\eqref{eq:hierarchy-hamiltonian}. The invariant restriction $v_j=-u_j$
again gives $a_0=0$ and
\begin{equation}
u_1'=u_2u_3,\qquad u_2'=u_3u_1,\qquad u_3'=u_1u_2,
\qquad v_j=-u_j.
\label{eq:duffing-reduced-modes}
\end{equation}
We seek the normalised Duffing equations \cite[Chap.~2, p.~13]{Rand2012}
\begin{equation}
U'=V,\qquad V'=-U-\alpha U^3,\qquad \alpha>0,
\label{eq:duffing-equations}
\end{equation}
with the same independent variable $z$. Put
$U=\Lambda u_1$, $V=\Lambda u_2u_3$, so that $U'=V$ holds
immediately. Retain $u_j^2=\rho-\gamma_j$ and
$\sum_j\gamma_j=0$. Then
\begin{equation}
u_2^2+u_3^2=2u_1^2+3\gamma_1,\qquad
V'=\Lambda u_1(u_2^2+u_3^2)
   =\frac{2}{\Lambda^2}U^3+3\gamma_1U.
\label{eq:duffing-projection-derivation}
\end{equation}
Matching the cubic and linear terms fixes
\begin{equation}
\boxed{\Lambda=i\sqrt{\frac2\alpha},\qquad
\gamma_1=-\frac13,\qquad
U=\Lambda u_1=-\Lambda v_1,\quad
V=\Lambda u_2u_3=\Lambda v_2v_3.}
\label{eq:duffing-projection}
\end{equation}
Thus the unit linear restoring coefficient is selected by the conserved
initial-data constraint
\begin{equation}
2u_1^2-u_2^2-u_3^2=-3\gamma_1=1.
\label{eq:duffing-constraint}
\end{equation}
It is preserved because every $u_j^2$ has derivative $2u_1u_2u_3$.
The oscillator energy is
\begin{equation}
K=\frac{U^2+V^2}{2}+\frac\alpha4U^4,\qquad
K'=V(U+\alpha U^3+V')=0.
\label{eq:duffing-energy}
\end{equation}

\subsection{Initial data and the scalar elliptic equation}

For real initial displacement $U_0$ and velocity $V_0$, define
\begin{equation}
R=1+\alpha U_0^2,\qquad
D=\sqrt{R^2+2\alpha V_0^2}=\sqrt{1+4\alpha K}.
\label{eq:duffing-lift-constants}
\end{equation}
A consistent lift to the canonical modes is
\begin{equation}
\begin{aligned}
u_1(0)&=-i\sqrt{\frac\alpha2}\,U_0,\qquad
u_2(0)=\frac{\sqrt\alpha\,V_0}{\sqrt{D+R}},\\
u_3(0)&=-\frac{i}{\sqrt2}\sqrt{D+R},\qquad
v_j(0)=-u_j(0).
\end{aligned}
\label{eq:duffing-initial-lift}
\end{equation}
Indeed $\Lambda u_1(0)=U_0$ and
$\Lambda u_2(0)u_3(0)=V_0$. Moreover,
$u_2(0)^2=(D-R)/2$ and $u_3(0)^2=-(D+R)/2$, which verify
\eqref{eq:duffing-constraint}. Since $R\ge1$, this lift is regular
for all real $U_0,V_0$ when $\alpha>0$.

The definitions $\rho=\frac13\sum_j u_j^2$ and
$\gamma_j=\rho(0)-u_j(0)^2$ now give
\begin{equation}
\gamma_1=-\frac13,\qquad
\gamma_2=\frac16-\frac D2,\qquad
\gamma_3=\frac16+\frac D2.
\label{eq:duffing-gamma}
\end{equation}
Hence the common scalar equation and invariants are
\begin{align}
\rho'^2&=4\prod_j(\rho-\gamma_j)=4\rho^3-g_2\rho-g_3,\notag\\
g_2&=\frac43+4\alpha K,\qquad
g_3=\frac8{27}+\frac43\alpha K.
\label{eq:duffing-invariants}
\end{align}
The projection also expresses the scalar coordinate directly in
mechanical variables:
\begin{equation}
\rho=-\frac\alpha2U^2-\frac13,\qquad \rho'=-\alpha UV.
\label{eq:duffing-mechanical-rho}
\end{equation}
Substituting $V^2=2K-U^2-\alpha U^4/2$ recovers exactly
\eqref{eq:duffing-invariants}, providing a check from the oscillator energy.
For $K>0$ the roots are distinct. The scalar solution is
\begin{equation}
\rho(z)=\wp(z-z_0),\qquad
\wp(-z_0)=-\frac\alpha2U_0^2-\frac13,\qquad
\wp'(-z_0)=-\alpha U_0V_0.
\label{eq:duffing-rho-solution}
\end{equation}
All elliptic functions below use the invariants in
\eqref{eq:duffing-invariants}; both coordinates of the initial elliptic
point are retained.

\subsection{Logarithmic derivatives and the sigma solution}

Choose the half-periods $h_j=\mu_j-z_0$ by
$\wp(h_j)=\gamma_j$, $\wp'(h_j)=0$. The canonical logarithmic
equations \eqref{eq:three-mode-logarithmic-rho} become
\begin{align}
\frac{d\log u_j}{dz}=\frac{d\log v_j}{dz}
&=-\frac{\rho'}{2(\gamma_j-\rho)}\notag\\
&=\zeta(z-z_0+h_j)-\zeta(z-z_0)-\zeta(h_j).
\label{eq:duffing-logarithmic-equations}
\end{align}
As before, the last equality follows from \eqref{eq:zeta-addition}.
Integration gives
\begin{equation}
F_j(z)=\frac{\sigma(z-z_0+h_j)}{\sigma(z-z_0)\sigma(h_j)}
          e^{-z\zeta(h_j)},\qquad
u_j(z)=\epsilon_jF_j(z),\quad v_j(z)=-u_j(z).
\label{eq:duffing-mode-solution}
\end{equation}
For nonzero initial modes, $\epsilon_j=u_j(0)/F_j(0)$.
An initial zero is normalised by its first nonzero derivative using
\eqref{eq:duffing-reduced-modes}, as in the Jacobi example.
Together with \eqref{eq:duffing-rho-solution}, this fixes the coupled
product $u_1u_2u_3=\wp'(z-z_0)/2$.
The oscillator solution is therefore
\begin{equation}
\boxed{U(z)=\Lambda\epsilon_1F_1(z),\qquad
V(z)=\Lambda\epsilon_2\epsilon_3F_2(z)F_3(z).}
\label{eq:duffing-sigma-solution}
\end{equation}
When every initial mode is nonzero, these may also be written as
$U=U_0F_1(z)/F_1(0)$ and
$V=V_0F_2(z)F_3(z)/[F_2(0)F_3(0)]$.
At a turning point $V_0=0$, the latter ratio must be replaced by
the derivative-normalised expression \eqref{eq:duffing-sigma-solution};
the velocity does not remain zero. The equilibrium $K=0$ gives
$U=V=0$, and the harmonic case $\alpha\to0$ is obtained by a limit.

For comparison with Section~\ref{sec:jacobi}, set
\begin{equation}
A=\sqrt{\frac{D-1}{\alpha}},\qquad
\Omega=\sqrt D,\qquad m=\frac{D-1}{2D}.
\label{eq:duffing-jacobi-parameters}
\end{equation}
The equivalent Jacobi form is
\begin{equation}
\begin{aligned}
U(z)&=A\,\mathrm{cn}(\Omega z+\theta,m),\\
V(z)&=-A\Omega\,\mathrm{sn}(\Omega z+\theta,m)
                   \mathrm{dn}(\Omega z+\theta,m).
\end{aligned}
\label{eq:duffing-jacobi-solution}
\end{equation}
The phase $\theta$ is chosen to satisfy both $U(0)=U_0$ and $V(0)=V_0$.
The Jacobi equations \eqref{eq:jacobi-initial-value-system}, together with
$\Omega^2(1-2m)=1$ and $2m\Omega^2/A^2=\alpha$, verify
\eqref{eq:duffing-equations}. This gives an independent elliptic-function
check of the sigma projection. An introduction to the elliptic-function
solution of the conservative oscillator is given by Rand
\cite[\S2.2]{Rand2012}.

Duffing reductions also occur in nonlinear optics: Holm treats optical
travelling-wave pulses \cite[\S4.5]{Holm2011}, while Sarma et al. obtain
a Duffing equation for a Stokes parameter of a PT-symmetric nonlinear
coupler \cite[\S VI, Eq.~(19)]{Sarma2014}.

\subsection{Numerical illustration}

\newcommand{\DuffingIntegrationError}{3.130\times 10^{-11}}
\newcommand{\DuffingEnergyError}{3.165\times 10^{-48}}
\newcommand{\DuffingJacobiError}{4.491\times 10^{-49}}

\begin{figure}[!htbp]
\centering
\includegraphics[width=\textwidth]{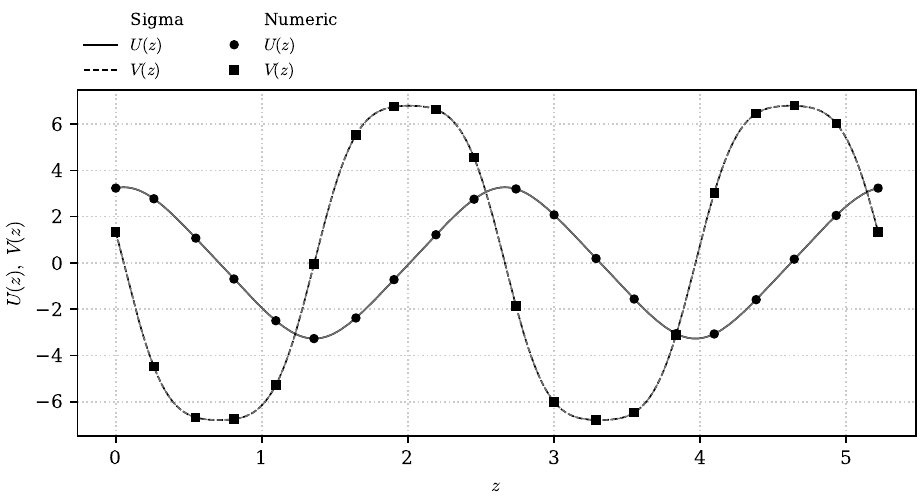}
\caption{Conservative Duffing motion for $\alpha=0.62$,
$U(0)=3.234$, $V(0)=1.34$ on $0\le z\le|8\omega_1|$.
Solid and dashed black lines are the displacement and velocity from the
canonical sigma solution; grey lines give the equivalent projection
from the $v_j$ modes. Circles and squares show independent numerical
integration. There are 201 analytic samples and 20 markers per variable;
the integration uses 8000 fourth-order Runge--Kutta steps.}
\label{fig:duffing}
\end{figure}

Take $\alpha=0.62$, $U_0=3.234$ and $V_0=1.34$.
Figure~\ref{fig:duffing} compares the sigma projection with independent
integration of the Duffing equations. On the plotted grid, their maximum
componentwise difference is $\DuffingIntegrationError$; comparison with
\eqref{eq:duffing-jacobi-solution} gives $\DuffingJacobiError$.
The elliptic evaluations use 50-digit arithmetic, and the maximum energy
error is $\DuffingEnergyError$. The companion notebook also checks the
canonical and projected differential equations and the invariant constraint.

\FloatBarrier
\section{The Lagrange top}
\label{sec:lagrange-top}

The Lagrange top is a heavy rigid body with a fixed point, equal transverse
moments of inertia and its centre of mass on the symmetry axis. It belongs
to the classical rigid-body problems treated in Lagrange's
\emph{M\'echanique analitique} of 1788 \cite{Lagrange1788}.
Gravity couples the body angular momentum to the direction of the vertical;
the changing inclination of the symmetry axis is called nutation.
Here the general three-mode sigma solution supplies both the angular
momentum and the body components of the vertical through an explicit
projection.

\subsection{The canonical member and its scalar solution}

Choose $N=3$, $\beta_j=1$, $c=1$ and $a_{j,k}=0$ in
\eqref{eq:hierarchy-hamiltonian}, retaining the linear coefficients $a_j$.
The Hamiltonian and equations are \eqref{eq:three-mode-hamiltonian}
and \eqref{eq:three-mode-equations}. In this case the six modes are
independent; no restriction $v_j=-u_j$ is imposed.
Keep the common definitions
\begin{equation}
\rho=-\frac13\sum_j u_jv_j,\qquad
u_jv_j=\gamma_j-\rho,\qquad
\gamma_j=u_j(0)v_j(0)+\rho(0),\quad \sum_j\gamma_j=0.
\label{eq:lagrange-rho-gamma}
\end{equation}
On $H_3=0$, the scalar equation is
\begin{equation}
\rho'^2=\left[a_0+\sum_j a_j(\gamma_j-\rho)\right]^2
              -4\prod_j(\gamma_j-\rho).
\label{eq:lagrange-rho-cubic}
\end{equation}
With $b_1=\sum_j a_j$, Section~\ref{sec:three-mode-solution} gives
\begin{equation}
\rho=\wp(z-z_0)-\frac{b_1^2}{12},\qquad
\wp(-z_0)=\rho(0)+\frac{b_1^2}{12},\quad
\wp'(-z_0)=\prod_j u_j(0)-\prod_j v_j(0),
\label{eq:lagrange-canonical-rho}
\end{equation}
using the invariants \eqref{eq:three-mode-invariants}.
The logarithmic derivatives remain
\begin{align}
\frac{d\log u_j}{dz}
 &=-a_j+\frac{a_0+\sum_k a_k(\gamma_k-\rho)-\rho'}
                  {2(\gamma_j-\rho)},\notag\\
\frac{d\log v_j}{dz}
 &=a_j-\frac{a_0+\sum_k a_k(\gamma_k-\rho)+\rho'}
                 {2(\gamma_j-\rho)}.
\label{eq:lagrange-canonical-logs}
\end{align}
Introducing the points $h_j=\mu_j-z_0$ of
\eqref{eq:three-mode-distinguished-points} and integrating with the zeta
addition identity gives exactly \eqref{eq:three-mode-sigma-solution}.
The initial modes fix its amplitudes through
\eqref{eq:three-mode-epsilon-v}--\eqref{eq:three-mode-amplitude-product}.
We next identify the corresponding factors in the mechanical equations.

\subsection{Mechanical variables and the nutation cubic}

Let $\mathbf S$ be the body angular momentum and $\mathbf R$ the body
components of the upward vertical unit vector. Put
$\alpha_1=I_1^{-1}=I_2^{-1}$, $\alpha_3=I_3^{-1}$ and
$B=mg\ell$. The Euler--Poisson equations are
\cites[Chap.~II]{Audin1996}[Chap.~VI, section~71]{Whittaker1937}
\begin{equation}
\dot{\mathbf S}=\mathbf S\times\boldsymbol\Omega
                  +B\mathbf R\times\mathbf e_3,\qquad
\dot{\mathbf R}=\mathbf R\times\boldsymbol\Omega,\qquad
\boldsymbol\Omega=(\alpha_1S_1,\alpha_1S_2,\alpha_3S_3).
\label{eq:lagrange-mechanical-equations}
\end{equation}
Dots denote derivatives in physical time $t$, and we take $z=t$.
The conserved quantities are
\begin{equation}
\begin{aligned}
K_0&=\frac{\alpha_1}{2}(S_1^2+S_2^2)
                   +\frac{\alpha_3}{2}s^2+BR_3,\\
K_1&=\mathbf S\cdot\mathbf R,\qquad
\mathbf R^2=1,\qquad S_3=s=S_3(0).
\end{aligned}
\label{eq:lagrange-integrals}
\end{equation}
Introduce the complex combinations
\begin{equation}
T_1=S_1+iS_2,\quad T_2=S_1-iS_2,\qquad
U_1=R_1-iR_2,\quad U_2=R_1+iR_2,
\label{eq:lagrange-complex-variables}
\end{equation}
and write $q=R_3$. Their products are
\begin{align}
T_1T_2&=\frac{2K_0-\alpha_3s^2-2Bq}{\alpha_1},&
U_1U_2&=1-q^2,\notag\\
T_1U_1&=K_1-sq+\frac{i\dot q}{\alpha_1},&
T_2U_2&=K_1-sq-\frac{i\dot q}{\alpha_1}.
\label{eq:lagrange-products}
\end{align}
Multiplying the last two and using the first two gives
\begin{equation}
\dot q^2=\alpha_1(1-q^2)(2K_0-\alpha_3s^2-2Bq)
                    -\alpha_1^2(K_1-sq)^2.
\label{eq:lagrange-nutation-cubic}
\end{equation}
Thus the inclination already lies on a cubic elliptic curve. Set
\begin{equation}
d_0=-\frac{\alpha_1(\alpha_1-\alpha_3)s^2}{12}
                     -\frac{\alpha_1K_0}{6},\qquad
w=d_0+\frac{\alpha_1B}{2}q.
\label{eq:lagrange-nutation-shift}
\end{equation}
Substitution removes the quadratic term, so
$\dot w^2=4w^3-g_2w-g_3$ and
\begin{equation}
w=\wp(t-t_0),\qquad
q=\frac{2[\wp(t-t_0)-d_0]}{\alpha_1B}.
\label{eq:lagrange-nutation-solution}
\end{equation}
The initial values of $q$ and $\dot q=\alpha_1(R_1S_2-R_2S_1)$
fix both $\wp(-t_0)$ and $\wp'(-t_0)$.

\subsection{The mechanical sigma factors}

To reconstruct the transverse components, choose points
$\bar\mu_j$ with $\wp(\bar\mu_j)=d_j$ and
$\wp'(\bar\mu_j)=p_j$, where
\begin{align}
d_1&=\frac{\alpha_1K_0}{3}
       -\frac{\alpha_1(\alpha_1+2\alpha_3)s^2}{12},&
p_1&=\frac{i\alpha_1^2}{4}
             (\alpha_3s^3-2sK_0+2BK_1),\notag\\
d_2&=d_0-\frac{\alpha_1B}{2},&
p_2&=\frac{i\alpha_1^2B}{2}(K_1+s),\notag\\
d_3&=d_0+\frac{\alpha_1B}{2},&
p_3&=\frac{i\alpha_1^2B}{2}(K_1-s).
\label{eq:lagrange-mechanical-points}
\end{align}
The last two labels are chosen to match the initial-data chart below.
Each pair satisfies the Weierstrass cubic obtained from
\eqref{eq:lagrange-nutation-cubic}. Define also
\begin{equation}
\lambda_1=is(\alpha_1/2-\alpha_3),\qquad
\lambda_2=\lambda_3=is(\alpha_3-\alpha_1)/2.
\label{eq:lagrange-rates}
\end{equation}
Equations \eqref{eq:lagrange-mechanical-equations} give
\begin{align}
\dot T_1&=i(\alpha_1-\alpha_3)sT_1-iBU_2,&
\dot T_2&=-i(\alpha_1-\alpha_3)sT_2+iBU_1,\notag\\
\dot U_1&=i\alpha_3sU_1-i\alpha_1qT_2,&
\dot U_2&=-i\alpha_3sU_2+i\alpha_1qT_1.
\label{eq:lagrange-transverse-equations}
\end{align}
Divide by the component being differentiated and use the product relations
\eqref{eq:lagrange-products}. Partial fractions, with $X=t-t_0$, give
\begin{align}
\frac{\dot T_1}{T_1}
 &=\lambda_1+\frac{\wp'(X)+p_1}{2[\wp(X)-d_1]},&
\frac{\dot T_2}{T_2}
 &=-\lambda_1+\frac{\wp'(X)-p_1}{2[\wp(X)-d_1]},\notag\\
\frac{\dot U_1}{U_1}
 &=\lambda_2+\lambda_3+
     \sum_{j=2}^3\frac{\wp'(X)+p_j}{2[\wp(X)-d_j]},&
\frac{\dot U_2}{U_2}
 &=-\lambda_2-\lambda_3+
     \sum_{j=2}^3\frac{\wp'(X)-p_j}{2[\wp(X)-d_j]}.
\label{eq:lagrange-mechanical-logs}
\end{align}
These are the same fractions that occur in the canonical logarithmic
equations. The zeta addition identity integrates them through
\begin{equation}
\Phi_j^\pm(t)=\frac{\sigma(t-t_0\pm\bar\mu_j)}
 {\sigma(t-t_0)\sigma(\bar\mu_j)}e^{\mp t\zeta(\bar\mu_j)},\qquad
\frac{d\log\Phi_j^\pm}{dt}
 =\frac{\wp'(X)\mp p_j}{2[\wp(X)-d_j]}.
\label{eq:lagrange-phi}
\end{equation}
Since $\Phi_j^-\Phi_j^+=d_j-\wp(X)$, the two paired products
in \eqref{eq:lagrange-products} fix the prefactors:
\begin{equation}
\boxed{\begin{aligned}
T_1&=\frac{2\xi_2}{\alpha_1}e^{\lambda_1t}\Phi_1^-,&
T_2&=\frac{2}{\alpha_1\xi_2}e^{-\lambda_1t}\Phi_1^+,\\
U_1&=\frac{2i\xi_4}{\alpha_1B}
           e^{(\lambda_2+\lambda_3)t}\Phi_2^-\Phi_3^-,&
U_2&=\frac{2i}{\alpha_1B\xi_4}
           e^{-(\lambda_2+\lambda_3)t}\Phi_2^+\Phi_3^+.
\end{aligned}}
\label{eq:lagrange-transverse-sigma}
\end{equation}
The mixed products $T_1U_1$ and $T_2U_2$ impose the compatibility condition
\begin{equation}
\xi_2\xi_4=\exp\left[t_0\left(\frac{i\alpha_1s}{2}
                              -\sum_j\zeta(\bar\mu_j)\right)\right].
\label{eq:lagrange-amplitude-product}
\end{equation}
This follows by comparing the leading cubic poles at $t=t_0$.
The points satisfy $\sum_j\bar\mu_j=0$ modulo the period lattice;
their representatives and the exponential constants are chosen together.

\subsection{Identification with the canonical solution}

Write
\begin{equation}
u_j=\iota_je^{\lambda_jt}\Phi_j^-,\qquad
v_j=\iota_j^{-1}e^{-\lambda_jt}\Phi_j^+.
\label{eq:lagrange-canonical-phi}
\end{equation}
These coincide with the canonical sigma solution
\eqref{eq:three-mode-sigma-solution} under
\begin{equation}
z=t,\qquad z_0=t_0,\qquad
\mu_j=z_0-\bar\mu_j,\qquad \epsilon_j=-\iota_j.
\label{eq:lagrange-sigma-identification}
\end{equation}
Matching the exponential rates requires $-a_j+b_1/2=\lambda_j$,
which fixes the hierarchy coefficients:
\begin{equation}
\boxed{a_1=-i(\alpha_1-\alpha_3)s,\qquad
a_2=a_3=-\frac i2\alpha_3s,\qquad b_1=-i\alpha_1s.}
\label{eq:lagrange-canonical-coefficients}
\end{equation}
In particular $h_j=-\bar\mu_j$, so
$\gamma_j=d_j-b_1^2/12$ and $\wp'(h_j)=-p_j$.
The scalar coordinates are related by
$w=\rho+b_1^2/12$. Substitution into
\eqref{eq:lagrange-rho-cubic} gives the same Weierstrass equation as
\eqref{eq:lagrange-nutation-cubic}, with no change of time.

Choose $\iota_1=\xi_2$ and $\iota_2\iota_3=\xi_4$.
Substituting \eqref{eq:lagrange-canonical-phi} into
\eqref{eq:lagrange-transverse-sigma} and recovering real components gives
\begin{equation}
\boxed{\begin{aligned}
S_1&=\frac{u_1+v_1}{\alpha_1},&
S_2&=\frac{i(v_1-u_1)}{\alpha_1},& S_3&=s,\\
R_1&=\frac{i(u_2u_3+v_2v_3)}{\alpha_1B},&
R_2&=\frac{v_2v_3-u_2u_3}{\alpha_1B},\\
R_3&=-\frac{u_2v_2+u_3v_3}{\alpha_1B}.
\end{aligned}}
\label{eq:lagrange-projection}
\end{equation}
For example, $u_2v_2+u_3v_3=d_2+d_3-2w=2d_0-2w$,
so the last expression is precisely the nutation solution
\eqref{eq:lagrange-nutation-solution}. Differentiating the projection
using Hamilton's equations recovers all six Euler--Poisson equations.

The unit-vector constraint follows from
\begin{equation}
\mathbf R^2=\frac{(u_2v_2-u_3v_3)^2}{(\alpha_1B)^2}.
\label{eq:lagrange-unit-constraint}
\end{equation}
Take the conserved branch $u_2v_2-u_3v_3=-\alpha_1B$.
For initial top data with $\mathbf R(0)^2=1$, a convenient local lift is
\begin{equation}
\begin{aligned}
u_1(0)&=\frac{\alpha_1}{2}[S_1(0)+iS_2(0)],&
v_1(0)&=\frac{\alpha_1}{2}[S_1(0)-iS_2(0)],\\
u_2(0)&=-\frac{\alpha_1B}{2}[iR_1(0)+R_2(0)],&
v_2(0)&=\frac{R_3(0)+1}{iR_1(0)+R_2(0)},\\
u_3(0)&=1,&v_3(0)&=\frac{\alpha_1B}{2}[1-R_3(0)].
\end{aligned}
\label{eq:lagrange-initial-lift}
\end{equation}
Finally choose $a_0=\prod_j u_j(0)+\prod_j v_j(0)
-\sum_j a_ju_j(0)v_j(0)$ and compute $\rho(0),\gamma_j$.
The value $u_3(0)=1$ fixes a free mode normalisation; $u_3$ still evolves.
This chart requires $\alpha_1B\ne0$ and $iR_1(0)+R_2(0)\ne0$.
Other charts or limits handle vanishing denominators and degenerate curves.

\subsection{Numerical illustration}

\newcommand{\LagrangeProjectionError}{7.684\times 10^{-50}}
\newcommand{\LagrangeIntegrationError}{1.914\times 10^{-11}}

\begin{figure}[!htbp]
\centering
\includegraphics[width=\textwidth]{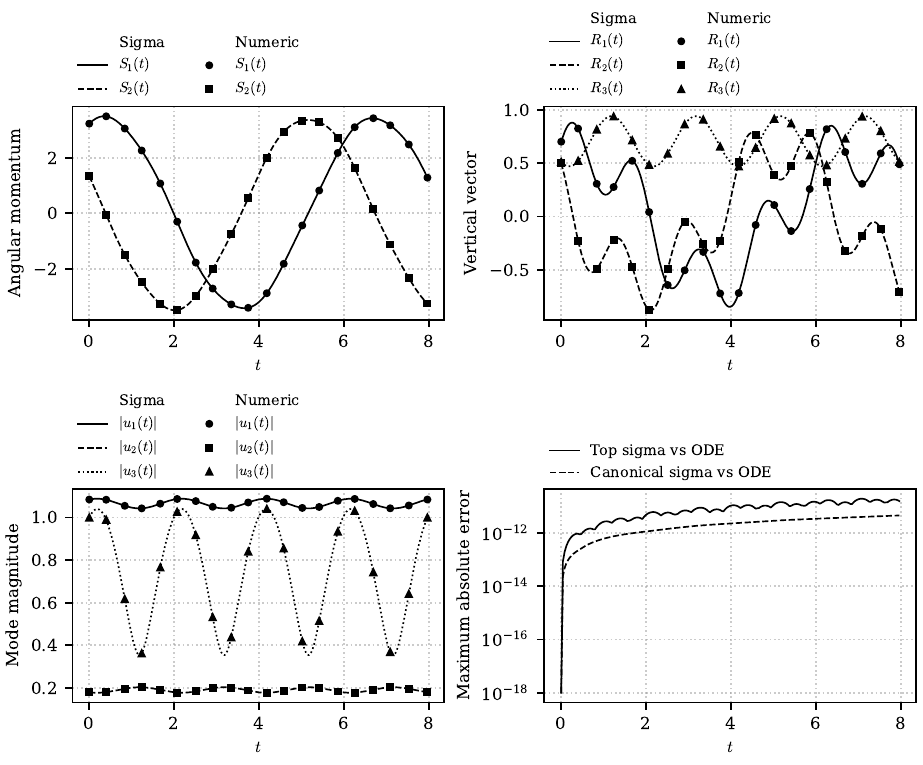}
\caption{Lagrange-top motion for \eqref{eq:lagrange-numerical-data} on
$0\le t\le|8\omega_1|$. Black lines give sigma solutions, with solid,
dashed and dotted styles for successive components; circles, squares
and triangles show independent integration. The constant $S_3=4.14$
is omitted. The lower panels compare canonical-mode magnitudes and
the maximum absolute integration discrepancies. There are 201 analytic
samples, 20 markers per curve and 8000 fourth-order Runge--Kutta steps.}
\label{fig:lagrange}
\end{figure}

Take $\alpha_1=0.62$, $\alpha_3=0.83$, $B=0.67$ and
\begin{equation}
\mathbf S(0)=(3.234,1.34,4.14),\qquad
\mathbf R(0)=(0.7,0.5,\sqrt{0.26}).
\label{eq:lagrange-numerical-data}
\end{equation}
Figure~\ref{fig:lagrange} compares the sigma solution with independent
integration of the mechanical and canonical equations. Over the plotted
grid, the projected canonical sigma solution and the mechanical sigma
solution differ by at most $\LagrangeProjectionError$.
Their maximum difference from Euler--Poisson integration is
$\LagrangeIntegrationError$. The elliptic evaluations use 50-digit
arithmetic; the companion notebook also verifies the projected equations
and agreement of the two pairs of elliptic invariants symbolically.

\FloatBarrier
\section{Dixon elliptic functions}
\label{sec:dixon}

Dixon studied the elliptic functions associated with the cubic
$u^3+v^3-3\alpha uv=1$ in 1890 \cite{Dixon1890}.
For $\alpha=0$ the functions parametrise the Fermat cubic
$u^3+v^3=1$, much as sine and cosine parametrise a circle.
The parameter $\alpha$ retains the more general cubic family.
Within the Hamiltonian hierarchy these functions arise by identifying
three equal modes. Their sigma solution is distinguished by a
third-period point, complementing the half-period points of the Jacobi
and Euler reductions.

\subsection{The equal-mode member of the hierarchy}

In \eqref{eq:hierarchy-hamiltonian}, take $N=3$, $\beta_j=1$,
$c=1$, $a_j=\alpha$, $a_{j,k}=0$ and $a_0=p$. Then
\begin{equation}
H_3=u_1u_2u_3+v_1v_2v_3-\alpha\sum_j u_jv_j-p.
\label{eq:dixon-three-mode-hamiltonian}
\end{equation}
Equal initial modes select the invariant family
$u_1=u_2=u_3=u$, $v_1=v_2=v_3=v$. Deriving the six Hamiltonian
equations before imposing this restriction gives
\begin{equation}
u'=v^2-\alpha u,\qquad v'=\alpha v-u^2,\qquad
u^3+v^3-3\alpha uv=p.
\label{eq:dixon-equations}
\end{equation}
The last relation is $H_3=0$ and is conserved by the two equations.
An equivalent one-pair member has $N=1$, $\beta_1=3$, $c=1/3$,
$a_1=\alpha$, $a_{1,1}=0$, $a_0=p/3$, with
\begin{equation}
H_1=\frac{u^3+v^3-p}{3}-\alpha uv.
\label{eq:dixon-one-pair-hamiltonian}
\end{equation}
The restricted three-mode Hamiltonian is $3H_1$; the factor $1/3$
in the one-pair form preserves the same independent variable $z$.
We retain the three-mode coordinate $\rho$ below.

The initial values $(u,v)(0)=(0,1)$ fix $p=1$. With these data
write $u=\mathrm{sm}(z;\alpha)$, $v=\mathrm{cm}(z;\alpha)$;
the classical Dixon functions are the case $\alpha=0$.

\subsection{The scalar coordinate and the third-period point}

The definitions \eqref{eq:three-mode-rho-definition} and
\eqref{eq:three-mode-rho-gamma} simplify to
\begin{equation}
\rho=-uv,\qquad \gamma_1=\gamma_2=\gamma_3=0,\qquad
\rho'=u^3-v^3,\qquad b_1=3\alpha.
\label{eq:dixon-rho-gamma}
\end{equation}
Consequently the common scalar cubic becomes
\begin{equation}
\rho'^2=(p-3\alpha\rho)^2+4\rho^3.
\label{eq:dixon-rho-cubic}
\end{equation}
Put $d=3\alpha^2/4$ and $w=\rho+d$. Then
\begin{align}
w'^2&=4w^3-g_2w-g_3,\notag\\
g_2&=\frac{27}{4}\alpha^4+6\alpha p,\qquad
g_3=-\frac{27}{8}\alpha^6-\frac92\alpha^3p-p^2.
\label{eq:dixon-invariants}
\end{align}
Thus $\rho=\wp(z-z_0)-d$ and $uv=d-\wp(z-z_0)$, where
\begin{equation}
\wp(-z_0)=d-u(0)v(0),\qquad
\wp'(-z_0)=u(0)^3-v(0)^3.
\label{eq:dixon-initial-point}
\end{equation}
All elliptic functions in this section use \eqref{eq:dixon-invariants}.

The three distinguished points of
\eqref{eq:three-mode-distinguished-points} now coincide. Denote their
common representative by $\xi$:
\begin{equation}
\wp(\xi)=d,\qquad \wp'(\xi)=p.
\label{eq:dixon-distinguished-point}
\end{equation}
For $p\ne0$, the elliptic equation gives
$\wp''(\xi)=6d^2-g_2/2=-3\alpha p$. The duplication identity then yields
\begin{equation}
\wp(2\xi)=-2d+\frac14
                 \left(\frac{\wp''(\xi)}{\wp'(\xi)}\right)^2=d,
\qquad \wp'(2\xi)=-p.
\label{eq:dixon-duplication}
\end{equation}
Hence $2\xi$ represents $-\xi$ on the elliptic curve, so $3\xi$ is a
period. This is the geometric simplification associated with equal modes.
The curve is nonsingular when
$g_2^3-27g_3^2=-27p^3(p+\alpha^3)\ne0$.

\subsection{Logarithmic derivatives and sigma normalisation}

With $Z=z-z_0$, substitute \eqref{eq:dixon-rho-gamma} into
\eqref{eq:three-mode-logarithmic-rho}. The resulting equations are
\begin{align}
\frac{u'}u&=\frac\alpha2+
       \frac{\wp'(Z)-p}{2[\wp(Z)-d]},\notag\\
\frac{v'}v&=-\frac\alpha2+
       \frac{\wp'(Z)+p}{2[\wp(Z)-d]}.
\label{eq:dixon-logarithmic-equations}
\end{align}
Using the zeta addition identity and writing
$\kappa=\alpha/2-\zeta(\xi)$ gives
\begin{equation}
\begin{aligned}
u(z)&=\epsilon\frac{\sigma(Z+\xi)}{\sigma(Z)\sigma(\xi)}
                         e^{\kappa z},\\
v(z)&=\frac1\epsilon\frac{\sigma(Z-\xi)}{\sigma(Z)\sigma(\xi)}
                         e^{-\kappa z}.
\end{aligned}
\label{eq:dixon-canonical-sigma}
\end{equation}
These are the equal-mode specialisation of
\eqref{eq:three-mode-sigma-solution}; their product is
$\wp(\xi)-\wp(Z)$ by \eqref{eq:sigma-product}.

Now take the Dixon initial values, so $p=1$.
Equation \eqref{eq:dixon-initial-point} permits $z_0=\xi$, since
$\wp(-\xi)=d$ and $\wp'(-\xi)=-1$. The zero initial value of $u$
is normalised through $u'(0)=1$. Differentiating its sigma factor at
zero gives $-1/\sigma(\xi)^2$, hence
$\epsilon=-\sigma(\xi)^2$. Therefore
\begin{equation}
u=-\frac{\sigma(\xi)\sigma(z)}{\sigma(z-\xi)}e^{\kappa z},\qquad
v=-\frac{\sigma(z-2\xi)}{\sigma(\xi)^3\sigma(z-\xi)}e^{-\kappa z}.
\label{eq:dixon-normalised-sigma}
\end{equation}
The second initial value follows from the sigma doubling identity:
$\wp'(\xi)=-\sigma(2\xi)/\sigma(\xi)^4=1$ implies $v(0)=1$.
Thus the constants are fixed by the coupled initial-value system,
including the initial zero, without dividing by $u(0)$.

\subsection{Using the third-period relation}

Write $3\xi=2n\omega_1+2l\omega_3$ and
$E=n\zeta(\omega_1)+l\zeta(\omega_3)$, with integers $n,l$.
Zeta duplication and quasi-periodicity give
\begin{equation}
\zeta(2\xi)=2\zeta(\xi)-\frac32\alpha
           =-\zeta(\xi)+2E,\qquad \kappa=-\frac23E.
\label{eq:dixon-zeta-period}
\end{equation}
Since $z-2\xi=(z+\xi)-3\xi$, sigma quasi-periodicity converts the
second numerator in \eqref{eq:dixon-normalised-sigma} into a constant
times $\sigma(z+\xi)e^{3\kappa z}$. Fixing the constant by $v(0)=1$
gives the compact formulas
\begin{equation}
\boxed{\begin{aligned}
\mathrm{sm}(z;\alpha)&=-\frac{\sigma(\xi)\sigma(z)}{\sigma(z-\xi)}
                              e^{\kappa z},\\
\mathrm{cm}(z;\alpha)&=-\frac{\sigma(z+\xi)}{\sigma(z-\xi)}
                              e^{2\kappa z}.
\end{aligned}}
\label{eq:dixon-compact-sigma}
\end{equation}
Their cubic identity is
\begin{equation}
\mathrm{sm}^3+\mathrm{cm}^3
       -3\alpha\,\mathrm{sm}\,\mathrm{cm}=1.
\label{eq:dixon-cubic-identity}
\end{equation}
At $\alpha=0$, the invariants are $g_2=0$, $g_3=-1$ and this is
the Fermat cubic. The formulas use compatible representatives of $\xi$
and the periods; zeros of $\sigma(z-\xi)$ are handled as poles or by
local limits. Singular curves require the corresponding degenerations.

\subsection{Numerical illustration}

\newcommand{\DixonIntegrationError}{1.356\times 10^{-15}}
\newcommand{\DixonCubicError}{4.276\times 10^{-50}}
\newcommand{\DixonRatioError}{2.673\times 10^{-50}}

\begin{figure}[!htbp]
\centering
\includegraphics[width=\textwidth]{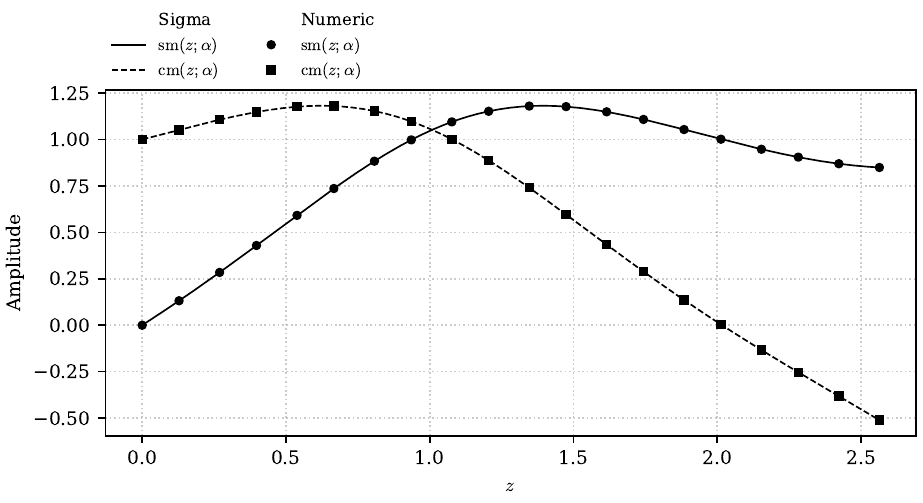}
\caption{Dixon functions for $\alpha=0.4$ on $0\le z\le|2\omega_1|$.
Solid and dashed lines show the sigma solutions for $\mathrm{sm}$ and
$\mathrm{cm}$; circles and squares show independent numerical integration.
The curves use 201 analytic samples and 20 markers per function; the
integration uses 8000 fourth-order Runge--Kutta steps.}
\label{fig:dixon}
\end{figure}

Take $\alpha=0.4$ and $(u,v)(0)=(0,1)$.
Figure~\ref{fig:dixon} compares \eqref{eq:dixon-compact-sigma} with
independent integration of \eqref{eq:dixon-equations}. Their maximum
componentwise difference on the plotted grid is $\DixonIntegrationError$.
The compact $\mathrm{cm}$ ratio agrees with the unsimplified canonical
expression \eqref{eq:dixon-normalised-sigma} to within
$\DixonRatioError$, and the maximum error in
\eqref{eq:dixon-cubic-identity} is $\DixonCubicError$.
The elliptic evaluations use 50-digit arithmetic. The companion notebook
also checks the third-period point, logarithmic equations and independent
integration of all six canonical modes.

\FloatBarrier
\section{Lemniscate functions and exponentials}
\label{sec:lemniscate}

Bernoulli introduced his figure-of-eight lemniscate in 1694
\cite{MacTutorLemniscate}. Its arc length leads to elliptic integrals
\cite[\S19.30]{DLMF}, and their inverses play a role analogous to the
trigonometric functions for the circle. Here the lemniscate sine and
cosine come from an equal-mode reduction of a four-mode Hamiltonian,
the fourth-order counterpart of the Dixon construction. Their complex
combinations give lemniscate exponentials, whose sigma formulas involve
a quarter-period point.

\subsection{The four-mode member of the hierarchy}

In \eqref{eq:hierarchy-hamiltonian}, choose $N=4$, $\beta_j=1$,
$c=-i/4$, $a_j=-i$, $a_{j,l}=-i/16$ for all $j,l$, and $a_0=4k$.
Writing $X=\sum_j u_jv_j$, the Hamiltonian is
\begin{equation}
H_4=-\frac i4\left(\prod_{j=1}^4u_j+\prod_{j=1}^4v_j\right)
                  +iX+\frac i{32}X^2-4k.
\label{eq:lemniscate-four-mode-hamiltonian}
\end{equation}
Derive its eight equations before selecting equal initial modes.
The invariant family $u_j=u$, $v_j=v$ then satisfies
\begin{equation}
u'=iu+\frac i4u^2v-\frac i4v^3,\qquad
v'=-iv-\frac i4uv^2+\frac i4u^3.
\label{eq:lemniscate-canonical-equations}
\end{equation}
On this family $H_4=4H_1$, where
\begin{equation}
H_1=\mathcal K-k,\qquad
\mathcal K=-\frac i{16}(u^4+v^4)+\frac i8u^2v^2+iuv.
\label{eq:lemniscate-one-pair-hamiltonian}
\end{equation}
The Hamiltonian $H_1$ generates the same equations in $z$.
It is the weighted one-pair member with $N=1$, $\beta_1=4$,
$c=-i/16$, $a_1=-i$, $a_{1,1}=-i/4$ and $a_0=k$.
As in the Dixon example, we retain the scalar coordinate of the
equal-mode system before identifying the pairs.

\subsection{The lemniscate projection}

Set
\begin{equation}
u=C+iS,\qquad v=C-iS,\qquad
C=\frac{u+v}{2},\quad S=\frac{u-v}{2i}.
\label{eq:lemniscate-projection}
\end{equation}
Substituting \eqref{eq:lemniscate-canonical-equations} gives
\begin{equation}
S'=(1+S^2)C,\qquad C'=-(1+C^2)S.
\label{eq:lemniscate-real-equations}
\end{equation}
The initial values $u(0)=v(0)=1$ give $S(0)=0$, $C(0)=1$ and
define the lemniscate sine $S=\mathrm{sl}(z)$ and lemniscate cosine
$C=\mathrm{cl}(z)$ in the normalisation used here. In these variables
\begin{equation}
\mathcal K=i(C^2+S^2+C^2S^2),\qquad k=i.
\label{eq:lemniscate-energy}
\end{equation}
Consequently
\begin{equation}
C^2+S^2+C^2S^2=1,\qquad
C^2=\frac{1-S^2}{1+S^2},\qquad S'^2=1-S^4.
\label{eq:lemniscate-identities}
\end{equation}
The sign is fixed by $S'(0)=1$. Near zero this means
$z=\int_0^{S(z)}(1-s^4)^{-1/2}\,ds$ on the branch positive at zero,
which identifies the lemniscatic inverse integral.
The complex combinations
\begin{equation}
\boxed{u=\mathrm{cl}(z)+i\,\mathrm{sl}(z),\qquad
v=\mathrm{cl}(z)-i\,\mathrm{sl}(z)}
\label{eq:lemniscate-exponentials}
\end{equation}
are called lemniscate exponentials here by analogy with Euler's formula
$e^{iz}=\cos z+i\sin z$ and its counterpart
$e^{-iz}=\cos z-i\sin z$: lemniscate cosine and sine take the places
of ordinary cosine and sine. On the real axis,
$v=\overline u$ and $|u|^2=C^2+S^2=1-C^2S^2$, so their modulus
varies with $z$.

\subsection{The scalar coordinate and its quarter-period point}

The four-mode definitions \eqref{eq:hierarchy-rho-definition} and
\eqref{eq:hierarchy-rho-gamma} reduce to
\begin{equation}
\rho=-uv,\qquad \gamma_j=0\quad(j=1,\ldots,4),\qquad
\rho'=-\frac i4(u^4-v^4).
\label{eq:lemniscate-rho-gamma}
\end{equation}
On the energy level $\mathcal K=i$, elimination of the sum
$u^4+v^4=2\rho^2-16\rho-16$ gives
\begin{equation}
\rho'^2=4\rho^3-12\rho^2-32\rho-16.
\label{eq:lemniscate-rho-cubic}
\end{equation}
Although the interaction contains four modes, this equal-mode energy
level reduces to a cubic. The substitution $w=\rho-1$ gives
\begin{equation}
w'^2=4w^3-44w-56,\qquad
\rho=1+\wp(z-z_0),\qquad uv=-1-\wp(z-z_0).
\label{eq:lemniscate-weierstrass-solution}
\end{equation}
All Weierstrass functions below use $(g_2,g_3)=(44,56)$.
These invariants describe the product $uv$; they need not be the
invariants of a Weierstrass representation of $\mathrm{sl}$ itself.
The initial conditions require $\wp(-z_0)=-2$, $\wp'(-z_0)=0$.

Choose a point $\nu$ by both coordinates:
\begin{equation}
\wp(\nu)=-1,\qquad \wp'(\nu)=4i.
\label{eq:lemniscate-quarter-point}
\end{equation}
Here $\wp''(\nu)=6\wp(\nu)^2-44/2=-16$, so duplication yields
\begin{equation}
\wp(2\nu)=-2,\qquad \wp'(2\nu)=0.
\label{eq:lemniscate-duplication}
\end{equation}
Thus $2\nu$ is a nonzero half-period and $4\nu$ is a lattice period.
We may take $z_0=2\nu$, satisfying both initial product conditions.

\subsection{Logarithmic derivatives and the sigma solution}

The Hamiltonian and the product derivative give, on $k=i$,
\begin{equation}
\frac{u'}u=-i+\frac{\rho'-4i}{2\rho},\qquad
\frac{v'}v=i+\frac{\rho'+4i}{2\rho}.
\label{eq:lemniscate-logarithmic-rho}
\end{equation}
Substitute \eqref{eq:lemniscate-weierstrass-solution} and put $Z=z-z_0$.
Since $uv=\wp(\nu)-\wp(Z)$, these become
\begin{align}
\frac{u'}u&=-i+
       \frac{\wp'(Z)-\wp'(\nu)}{2[\wp(Z)-\wp(\nu)]},\notag\\
\frac{v'}v&=i+
       \frac{\wp'(Z)+\wp'(\nu)}{2[\wp(Z)-\wp(\nu)]}.
\label{eq:lemniscate-logarithmic-wp}
\end{align}
The same zeta addition identity used in the three-mode examples gives
\begin{align}
\frac{u'}u&=\zeta(Z+\nu)-\zeta(Z)-\zeta(\nu)-i,\notag\\
\frac{v'}v&=\zeta(Z-\nu)-\zeta(Z)+\zeta(\nu)+i.
\label{eq:lemniscate-logarithmic-zeta}
\end{align}
Integrating and normalising at $u(0)=v(0)=1$ gives
\begin{equation}
\boxed{\begin{aligned}
u(z)&=\frac{\sigma(z-z_0+\nu)\sigma(-z_0)}
 {\sigma(z-z_0)\sigma(-z_0+\nu)}
 e^{-z[\zeta(\nu)+i]},\\
v(z)&=\frac{\sigma(z-z_0-\nu)\sigma(-z_0)}
 {\sigma(z-z_0)\sigma(-z_0-\nu)}
 e^{z[\zeta(\nu)+i]},\qquad z_0=2\nu.
\end{aligned}}
\label{eq:lemniscate-sigma-solution}
\end{equation}
The functions $\mathrm{sl}=(u-v)/(2i)$ and $\mathrm{cl}=(u+v)/2$
follow by projection. The sign $\wp'(\nu)=4i$ fixes the signs of
the sigma shifts and exponentials. Period representatives are used
consistently, and ratios are evaluated in regular local charts.

An independent Jacobi representation is
\begin{equation}
\mathrm{sl}(z)=\mathrm{sn}(z,-1),\qquad
\mathrm{cl}(z)=\mathrm{cd}(z,-1)
             =\frac{\mathrm{cn}(z,-1)}{\mathrm{dn}(z,-1)}.
\label{eq:lemniscate-jacobi}
\end{equation}
Here $-1$ is the Jacobi parameter $m$.
For example, $\mathrm{dn}^2(z,-1)=1+\mathrm{sn}^2(z,-1)$ makes
the derivative of $\mathrm{sn}$ equal to $(1+S^2)C$; differentiating
$\mathrm{cn}/\mathrm{dn}$ gives $-(1+C^2)S$.
The initial values agree with \eqref{eq:lemniscate-real-equations}.

\subsection{Numerical illustration}

\newcommand{\LemniscateIntegrationError}{1.236\times 10^{-12}}
\newcommand{\LemniscateInvariantError}{3.688\times 10^{-50}}
\newcommand{\LemniscateJacobiError}{7.977\times 10^{-50}}

\begin{figure}[!htbp]
\centering
\includegraphics[width=\textwidth]{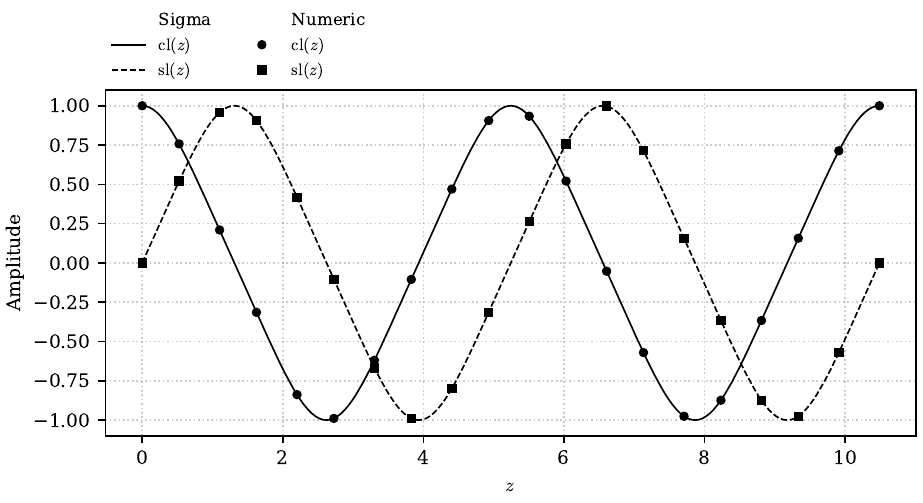}
\caption{Lemniscate cosine and sine on $0\le z\le8K(-1)$.
Solid and dashed lines are the projected sigma solutions for
$\mathrm{cl}=\operatorname{Re}u$ and $\mathrm{sl}=\operatorname{Im}u$;
circles and squares show independent numerical integration.
There are 201 analytic samples and 20 markers per function; the
integration uses 8000 fourth-order Runge--Kutta steps.}
\label{fig:lemniscate}
\end{figure}

Figure~\ref{fig:lemniscate} compares the projected sigma solution with
independent integration of \eqref{eq:lemniscate-real-equations} over two
real periods, $0\le z\le8K(-1)$. Their maximum componentwise difference
on the plotted grid is $\LemniscateIntegrationError$.
Comparison with the native Jacobi functions in
\eqref{eq:lemniscate-jacobi} gives $\LemniscateJacobiError$, and the
maximum error in the first integral \eqref{eq:lemniscate-identities}
is $\LemniscateInvariantError$. The elliptic evaluations use 50-digit
arithmetic. The companion notebook also independently integrates the
one-pair equations and all eight four-mode canonical equations.

\FloatBarrier
\section*{Computational note}

The numerical examples were computed in Python using mpmath
\cite{mpmath2026} for arbitrary-precision arithmetic and elliptic-function
evaluation, including its native Weierstrass functions. The calculations
use 50 decimal digits and a development version of mpmath, identified
in the bibliography. Independent numerical trajectories were obtained
with a classical fourth-order Runge--Kutta scheme implemented directly
in Python using mpmath arithmetic. The figures were drawn with
Matplotlib \cite{Hunter2007}; analytic curves use 201 samples and the
comparison markers show 20 selected samples. The companion notebooks
and figure-generation scripts provide the calculations and checks.

\clearpage
\printbibliography

\end{document}